\documentclass[11pt,letterpaper]{article}
\usepackage[letterpaper,margin=1in,footskip=26pt]{geometry}
\usepackage{microtype}
\ifdefined\pdfgentounicode
  \input{glyphtounicode}
  \InputIfFileExists{glyphtounicode-cmex.tex}{}{}
\fi
\usepackage{amsmath,amssymb,amsthm,mathtools}
\usepackage{booktabs,enumitem,xcolor,tikz}
\usetikzlibrary{arrows.meta,calc,decorations.pathreplacing}
\usepackage{titlesec}
\definecolor{ink}{HTML}{000000}
\definecolor{sea}{HTML}{000073}
\definecolor{brick}{HTML}{730000}
\definecolor{slate}{HTML}{555555}
\definecolor{urlink}{HTML}{135765}
\usepackage[unicode,bookmarksnumbered,bookmarksdepth=2,colorlinks,linkcolor=brick,citecolor=sea,
 urlcolor=urlink,pdftitle={Metric Repair and Testing via Metric Nearness},
 pdfauthor={Chenglin Fan},pdfsubject={Approximation algorithms and metric testing}]{hyperref}
\newtheorem{theorem}{Theorem}
\newtheorem{lemma}[theorem]{Lemma}
\newtheorem{proposition}[theorem]{Proposition}
\newtheorem{corollary}[theorem]{Corollary}
\theoremstyle{definition}
\newcommand{\MET}{\mathcal{M}}
\newcommand{\PP}{\mathcal{P}}
\newcommand{\Opt}{\mathrm{OPT}}
\newcommand{\E}{\mathbb{E}}
\newcommand{\R}{\mathbb{R}}
\newcommand{\ind}{\mathbf{1}}
\newcommand{\Law}{\mathbb P_{\mathrm{win}}}
\newcommand{\Sone}{S_{\!1}}
\newcommand{\hole}{\mathcal{H}}
\newcommand{\decr}{\mathcal{D}}
\newcommand{\Sgeneral}{S_{\!1,\decr}}
\newcommand{\dif}{\mathop{}\!\mathrm{d}}
\newcommand{\arxiv}[1]{\href{https://arxiv.org/abs/#1}{arXiv:#1}}
\newcommand{\pfref}[1]{\hyperref[#1]{Section~\ref*{#1}}}
\newcommand{\thmref}[1]{\hyperref[#1]{Theorem~\ref*{#1}}}
\newcommand{\lemref}[1]{\hyperref[#1]{Lemma~\ref*{#1}}}
\newcommand{\crefnum}[1]{\hyperref[#1]{Corollary~\ref*{#1}}}
\setlist{leftmargin=*,topsep=4pt,itemsep=2pt,parsep=0pt}
\titleformat{\section}{\large\bfseries\color{ink}}{\thesection}{0.7em}{}
\titleformat{\subsection}{\normalsize\bfseries\color{ink}}{\thesubsection}{0.65em}{}
\titlespacing*{\section}{0pt}{2ex plus .5ex minus .3ex}{.9ex}
\titlespacing*{\subsection}{0pt}{1.5ex plus .4ex minus .2ex}{.65ex}
\titlespacing*{\paragraph}{0pt}{1.5ex plus .4ex minus .2ex}{.8em}
\begin{document}
\setlength{\abovedisplayskip}{7pt plus 2pt minus 3pt}
\setlength{\belowdisplayskip}{7pt plus 2pt minus 3pt}
\setlength{\belowdisplayshortskip}{5pt plus 2pt minus 2pt}
\thispagestyle{empty}
\begin{center}
{\LARGE\normalfont
Metric Repair and Testing via Metric Nearness\par}
\vspace{3.4ex}
{\large\normalfont Chenglin Fan\par}
\vspace{3.5ex}
\textbf{Abstract}
\end{center}
\begin{list}{}{\setlength{\leftmargin}{.20in}\setlength{\rightmargin}{.20in}
  \setlength{\listparindent}{1.25em}\setlength{\parsep}{0pt}}
\item[]
Given a nonnegative dissimilarity for each pair of $n$ points, Metric
Violation Distance (MVD) asks for the fewest pairs to change to satisfy
all triangle inequalities. We give the first constant-factor approximation
for unrestricted MVD, improving the previous $O(\log n)$ bound. The
$\ell_1$ metric nearness program minimizes total absolute change.
Every exact optimum gives a $6.174$-approximation. When only increases
are allowed, the corresponding program gives a $3.326$-approximation
to the minimum number of increases. Both bounds hold for the union of
the edit sets of all optima of the respective program. Even a unique
unrestricted $\ell_1$ optimum can change nearly four times as many
pairs as necessary.

We bound the total edge load of an optimal dual packing of unbalanced
cycles. If a partial matrix has $h$ missing pairs and no fully specified
triangle is violated, increasing at most $5.174h$ specified distances
suffices for a pseudometric completion. Thus every input $\varepsilon$-far
from the pseudometrics contains $\Omega(\varepsilon n^2)$ edge-disjoint
violated triangles. For arbitrary nonnegative distances, our one-sided
nonadaptive tester matches the two-sided nonadaptive lower bound of Tan
and Teske for both metrics and pseudometrics, for all sufficiently large
$n$ and $0<\varepsilon\le1/80$. At $\varepsilon=n^{-1/2}$, this improves
the general query upper bound from $O(n^{4/3})$ to $O(n)$.
\end{list}

\section{Introduction}\label{sec:intro}
Consider three measured distances $(1,1,3)$. Changing just the longest
distance gives $(1,1,2)$. Changing all three gives $(4/3,4/3,8/3)$.
Both repairs minimize the total absolute change, since any repair
must close a gap of one. By what factor can minimizing total
absolute change inflate the edit count? How large can this factor
be when the minimizer is unique?

These questions relate two classical objectives. \emph{Metric Violation
Distance} (MVD) minimizes the number of changed pairs~\cite{FRV,GJ}.
The $\ell_1$ \emph{metric nearness} problem minimizes the sum of the
absolute changes~\cite{BDST}. Gilbert and Jain~\cite{GJ} studied the
latter as a convex surrogate for sparse repair. The best previous approximation
for MVD on $n$ points was $O(\log n)$, via randomized pivoting~\cite{CFLM}.
We show that on complete inputs \emph{every} exact nearness optimum
changes at most $6.174$ times the minimum number of pairs. Even a unique
optimum can require a factor arbitrarily close to four.

How many distances must we query to find a violation when the input
is far from satisfying the triangle inequalities~\cite{PR,BKW,TT}?
Tan and Teske~\cite{TT} obtained matching nonadaptive bounds for a
fixed distance range $[1,C]$ with $C>2$. We remove the range restriction
for the same testing parameters (\thmref{thm:testing}). Our completion
theorem shows that far inputs contain many edge-disjoint violated
triangles, which a tester can find in random submatrices.

\subsection{Two objectives for metric repair}\label{sec:model}
Let $V$ be a set of $n\ge2$ points and $E=\binom V2$. Write $ij$ for
the unordered pair $\{i,j\}$ and $(i,j)$ for an ordered pair.
A complete input assigns $w(ij)=w(i,j)\ge0$ to every pair.
All matrices are symmetric with zero diagonal. A repair is a member of
the class $\MET(V)$ of nonnegative weights $\widehat w$ satisfying
\[
  \widehat w(ik)\le \widehat w(ij)+\widehat w(jk)
  \qquad(i,j,k\in V\text{ distinct}).
\]
Thus $\MET(V)$ is the class of pseudometrics. Distinct points may have
distance zero. We also consider metrics in the strict sense
of~\cite{FRV}, which require positive off-diagonal distances.

The $\ell_0$ cost is the size of the edit set $S(\widehat w)$.
For unrestricted MVD with unit edit costs, define
\[
 S(\widehat w)=\{e\in E:\widehat w(e)\ne w(e)\},\qquad
 \Opt=\min_{\widehat w\in\MET(V)}|S(\widehat w)|.
\]
The graph and matrix formulations are called GMVD and MMVD,
respectively, in~\cite{FRV}. For $\ell_1$ metric nearness, define
\[
 \mathcal A=\mathop{\rm arg\,min}_{\widehat w\in\MET(V)}
          \sum_{e\in E}|\widehat w(e)-w(e)|,\qquad
 \Sone=\bigcup_{\widehat w\in\mathcal A} S(\widehat w).
\]
Thus $\Sone$ contains every pair changed by at least one minimizer. In the
opening example $\Opt=1$ and $|\Sone|=3$.

\paragraph{Allowed changes.}
Unrestricted repair allows both increases and decreases. The
increase-only problem (GMVID) requires $\widehat w\ge w$ edgewise,
and the decrease-only problem (GMVDD) requires
$\widehat w\le w$~\cite{GJ,FRV}. The latter has an exact solution
by shortest paths~\cite{BDST,GJ,FRV}. Let $d_w(ij)$ be the
shortest-path distance using edge lengths $w$. For any decrease-only
repair, the triangle inequalities along a shortest path imply
$\widehat w(ij)\le d_w(ij)\le w(ij)$. Thus every pair with
$d_w(ij)<w(ij)$ must change, and $d_w$ changes exactly these
pairs. We focus on unrestricted and increase-only repair.

\paragraph{Cycles and covers.}
A simple cycle $C$ is \emph{unbalanced} if one edge $t$, its
\emph{top edge}, is longer than all its other edges combined.
Identifying the cycle with its edge set and writing
$w(F)=\sum_{e\in F}w(e)$, the condition is $w(t)>w(C\setminus\{t\})$.
We call the remaining edges \emph{non-top edges}. An unbalanced
triangle is a violated triangle. A chord joins two nonconsecutive
vertices of a cycle. Every repair must decrease the top
edge or increase a non-top edge~\cite{FRV,FGRSV}.

A \emph{regular cover} meets every unbalanced cycle, a \emph{non-top
cover} contains at least one non-top edge of each unbalanced cycle, and
a \emph{top cover} contains every top edge. These covers characterize feasible
sets of allowed edits for unrestricted, increase-only, and decrease-only
repair, respectively~\cite{FRV}. We give the argument for the first
two variants in \pfref{sec:packing}.

\subsection{Main results}\label{sec:results}
\paragraph{Approximation by metric nearness.}
We solve the $\ell_1$ metric nearness program and return any optimal
matrix together with its edit set. To bound the number of edits, let
$L$ be the minimum weight of a fractional regular cover. Such a cover
assigns nonnegative weights to edges so that their sum on each unbalanced
cycle is at least one. Every repair gives an integral cover, so $L\le\Opt$.
For increase-only repair, a fractional cover counts only non-top edges
toward each constraint. We denote its optimum by $L^+$, the minimum
edit count by $\Opt^+$, and the union of the edit sets of all optimal
increase-only nearness solutions by $\Sone^+$.

\begin{theorem}[Metric nearness controls edit distance]\label{thm:main}
For every complete nonnegative input,
\[
   |\Sone|\le 6.174\,L\le 6.174\,\Opt,\qquad
   |\Sone^+|\le 3.326\,L^+\le 3.326\,\Opt^+ .
\]
On rational inputs, one linear program with $O(n^2)$ variables and
$O(n^3)$ constraints gives either guarantee in deterministic polynomial time.
\end{theorem}

Each union in \thmref{thm:main} is itself the edit set of a nearness
optimum. Two optima of the same program cannot change a pair in opposite
directions, since their midpoint would have strictly lower $\ell_1$ cost. Averaging one
optimal witness for each pair in a nonempty union realizes the entire
union. The algorithm can return any exact optimum without searching
for these witnesses.

The cover values can differ substantially. On $\{u,v,x_1,\ldots,x_m\}$,
$m\ge1$, set $w(uv)=3$, $w(x_ix_j)=2$ for $i\ne j$, and all other
weights to one. The only unbalanced cycles are the triangles $u,x_i,v$.
They share $uv$ and have disjoint non-top edges, so $L=1$ and $L^+=m$.

\paragraph{Edit costs.}
Costs are one unless otherwise specified. For positive vertex weights
$a_i$, let $c_e=c_{ij}=a_i a_j$ for $e=ij$, and $c(S)=\sum_{e\in S}c_e$.
The same guarantees hold with $c(S)$ in place of $|S|$. Under these costs,
$\Opt,\Opt^+$ are the minima of $c(S(\widehat w))$, and $L,L^+$ are
the minima of
$\sum_e c_e f_e$ over the respective fractional covers $f$.
The sets $\Sone,\Sone^+$ are defined using minimizers of
$\sum_e c_e|\widehat w(e)-w(e)|$ with the respective allowed changes.
We may also restrict decreases to any subset of edges, retaining the
factor $6.174$ relative to the corresponding fractional cover
(\pfref{sec:packing}).

On positive inputs, set $w_{\min}=\min_{e\in E}w(e)$. Raising every
off-diagonal distance below $w_{\min}$ to $w_{\min}$ preserves the
triangle inequalities and all unchanged pairs. It strictly lowers the
nearness objective if it changes any distance. Thus every nearness
optimum is positive, and requiring positivity leaves the minimum edit
cost unchanged.

In the opening example a sparsest nearness optimum solves MVD exactly.
The next result shows what can happen even with a unique optimum.

\begin{theorem}[Lower bound for the algorithm]\label{thm:lower}
For each integer $m\ge2$ there is a complete unit-cost instance on
$2m+1$ points with positive integral distances of size $O(m^2)$.
Its unique unrestricted $\ell_1$ minimizer $\widehat w^*$ satisfies
\[
  L=\Opt=\frac{m(m+1)}{2},\qquad
  \frac{|S(\widehat w^*)|}{\Opt}=4-\frac{6m+2}{m(m+1)}.
\]
\end{theorem}

The ratio tends to four even though $L=\Opt$. For a different family
in \pfref{sec:limits}, the integrality gaps $\Opt/L$ and $\Opt^+/L^+$
both approach two.

\paragraph{Metric completion and testing.}\label{sec:testresult}
A partial input specifies weights on $E_0\subseteq E$. A \emph{completion}
extends these weights to a pseudometric without changing them.
Even a \emph{locally consistent} input, one with no fully specified
violated triangle, may contain longer unbalanced cycles.

Edits are counted only on specified pairs, so
$S(\widehat w)=\{e\in E_0:\widehat w(e)\ne w(e)\}$.
Among pseudometrics with $\widehat w\ge w$ on $E_0$, the increase-only
program minimizes $\sum_{e\in E_0}c_e(\widehat w(e)-w(e))$. Again,
$\Sone^+$ is the union of the edit sets of its optima.

Throughout, $\log$ denotes the natural logarithm. Set $v=\log(3/2)$ and define
\[
 \alpha=2+\frac{v-1-\log v+12/25}{1-v},\qquad
 \kappa=\frac{\log 3}{1-v}.
\]
\begin{theorem}[Completion stability]\label{thm:completion}
For a locally consistent partial input with product costs
$c_{ij}=a_i a_j$, $a_i>0$, let $h=c(E\setminus E_0)$. Then
\[
                  c(\Sone^+)\le(\alpha+\kappa)h\le5.174h.
\]
With unit costs, increasing at most $5.174h$ specified distances
suffices for completion. For rational data, one linear program computes
the increases and the completion in polynomial time.
\end{theorem}

Now consider a complete input with unit costs. Let $\mathcal F$ be any
maximal family of edge-disjoint violated triangles. Every repair must
change a separate pair in each triangle. Conversely, deleting the
$3|\mathcal F|$ pairs in these triangles leaves no fully specified
violation of a triangle inequality, by maximality. Charging also for the
deleted pairs, \thmref{thm:completion} gives
\begin{equation}\label{eq:tri-summary}
     |\mathcal F|\le\Opt\le3(1+\alpha+\kappa)|\mathcal F|
                        \le18.522\,|\mathcal F|.
\end{equation}
The bounds also hold with $|\mathcal F|$ replaced by $\nu$, the
maximum number of edge-disjoint violated triangles. A greedy maximal
family already gives a constant-factor estimate of $\Opt$.

In the testing model, a query reveals the weight of one unordered pair.
Distance to a property is the minimum fraction of the $n^2$ matrix
entries that must change to attain it. Each edited pair contributes
$2/n^2$. For $0<\varepsilon\le1$, an input is \emph{$\varepsilon$-far}
if this distance exceeds $\varepsilon$. A tester must accept members
and reject $\varepsilon$-far inputs, each with probability at least $2/3$.
A two-sided tester may err in either case. A one-sided tester always
accepts members. Nonadaptive testers choose all queries before seeing
any answers.

If the input is more than $\varepsilon$ away from $\MET(V)$, then
$\Opt>\varepsilon n^2/2$. Using $18.522<19$ in~\eqref{eq:tri-summary}
gives more than $\varepsilon n^2/38$ edge-disjoint violated triangles.
This allows us to use the sampling argument of Tan and Teske~\cite{TT}
for arbitrary nonnegative distances. For strict metrics the tester also
checks for off-diagonal zeros.

\begin{theorem}[Optimal nonadaptive metric testing]\label{thm:testing}
For both pseudometrics and metrics with positive off-diagonal distances,
a one-sided nonadaptive tester uses $O(\mathcal Q(n,\varepsilon))$ queries,
where
\begin{equation}\label{eq:rate}
 \mathcal Q(n,\varepsilon)=
 \begin{cases}
 n^2 & 0<\varepsilon\le n^{-2},\\
 n/\sqrt{\varepsilon} & n^{-2}<\varepsilon\le n^{-1},\\
 \sqrt n/\varepsilon & n^{-1}<\varepsilon\le n^{-1/2},\\
 (n/\varepsilon)^{2/3} & n^{-1/2}<\varepsilon\le 1 .
 \end{cases}
\end{equation}
For sufficiently large $n$ and $0<\varepsilon\le1/80$, the lower bound of
Tan and Teske~\cite[Theorem~6.12]{TT} gives a matching
$\Omega(\mathcal Q(n,\varepsilon))$ even for two-sided nonadaptive testers.
\end{theorem}

For fixed $0<\varepsilon\le1/80$, the upper bound of Bao, Kannan, and
Waingarten~\cite{BKW} and the lower bound of Tan and Teske~\cite{TT}
already imply $\Theta(n^{2/3})$ queries. The improvement is in the
dependence on $\varepsilon$. For example, at $\varepsilon=n^{-1/2}$
the previous general upper bound gives $O(n^{4/3})$ queries, whereas
our tester uses $O(n)$.

\subsection{Overview of the approach}\label{sec:overview}
The algorithm solves a linear program with triangle inequalities.
Its analysis has to account for cycles of every length. The same
issue arises in testing. To see why, take four vertices $a,b,c,d$
with all distances one except $w(ad)=4$. The two chords $ac$ and $bd$
of the cycle $a,b,c,d,a$ together meet both violated triangles. Deleting them leaves no fully specified
triangle, yet the three-edge path $a,b,c,d$ still contradicts
$w(ad)=4$. We need to bound the cost of repairing these longer cycles even
when the distances span arbitrarily many scales.

\paragraph{One dual packing controls every nearness optimum.}
Consider unrestricted repair with unit costs. For an unbalanced cycle
$C$ with top edge $t$, the sum of the absolute changes on $C$ must be
at least its \emph{excess}, $w(t)-w(C\setminus\{t\})$. A shortest-path
argument shows that these inequalities characterize the feasible
upper bounds on the changes (\lemref{lem:projection}). Compare the
resulting program with the fractional regular cover. The two programs
have the same constraint matrix. The nearness program requires each
cycle to receive its excess, and the fractional cover requires one unit.

Both duals pack unbalanced cycles. A cycle \emph{charges} each
edge on which it consumes capacity. In unrestricted repair, this means
every edge of the cycle. The \emph{load} of an edge is the total mass of
cycles charging it. An edge is \emph{saturated} when its load equals its
capacity, here one. The nearness dual maximizes the sum of the excesses
weighted by packing mass. The cover dual maximizes total mass.

Fix any optimal nearness packing. Write $T$ for its total mass and
$\Lambda$ for the sum of its edge loads. By complementary slackness,
every edge changed by any nearness optimum is saturated in this one
packing. Feasibility for the cover dual then gives
\[
               |\Sone|\le\Lambda,\qquad T\le L\le\Opt .
\]
For increase-only repair, only non-top edges consume capacity, and the
corresponding inequalities are $|\Sone^+|\le\Lambda$ and
$T\le L^+\le\Opt^+$. When $T>0$, the ratio $\Lambda/T$ is the average
number of charged edges in a cycle sampled in proportion to its mass.
It suffices to find \emph{one} optimal packing with a bounded average.

\paragraph{Choosing a packing and exchanging paths.}
A natural way to shorten a cycle is to split it along a chord. Different
cycles can compete for capacity on the same chord. Our choice of
packing turns this obstacle into information about the loads.

Deleting the top edge of each cycle leaves a path. We keep both
orientations and write $k(P)$ for the number of edges of an oriented
path $P$. Let $z_P$ denote its mass. Among packings of maximum
weighted excess, minimize $\sum_P(k(P)-3/2)z_P$. Splitting a path
along a chord adds one edge and one path, so the penalty falls by $1/2$
per unit split. A child's signed excess is its closing weight minus
its path weight. We can discard a child of nonpositive excess since
even a two-edge path has positive penalty. Thus every specified chord
of a path of positive mass must already be saturated (\lemref{lem:chord}).

Among the remaining packings, maximize $-\sum_P z_P\log z_P$ using
the unnormalized masses, with $0\log0=0$. The resulting packing is
unique and invariant under path reversal. Consider two
paths of positive mass, each containing a segment from $a$ to $c$
of one or two edges and at least one non-top edge outside the segment.
We can swap the segments even if they have different lengths. The
exchange preserves the total excess, loads, and penalty. A repeated vertex or a nonpositive excess would allow
a strict improvement. Entropy maximization then makes the segment
independent of the rest of the path given its ordered endpoints
(\lemref{lem:exchange}). This extends the entropy argument of
Tan and Teske~\cite[Section~5.3]{TT} from cycles of a fixed length to
a packing that contains paths of different lengths.

\paragraph{How an order bounds the average length.}
Call four consecutive vertices $(a,b,c,d)$ on such a path a
\emph{window}. For fixed $c$, impose the comparison $a\succ_c b$ for
every window. The crucial point is that these comparisons are acyclic.
If another window imposes $b\succ_c b'$, we can replace the step
$(b,c)$ by $(b,b',c)$ while keeping the prefix and the successor $d$.
Following a cycle of comparisons would force a path to revisit a
vertex. We extend the comparisons to a strict total order
(\lemref{lem:order}).

Give each window on $P$ mass $z_P$. Write $Q$ for total window mass
and $U$ for the mass of paths whose top edge consumes capacity.
A path with $k$ edges contributes $k-2$ windows, so
$\Lambda=Q+2T+U$. For $Q>0$, sample a window $(A,B,C,D)$ in
proportion to its mass. Write $H(X)$ for Shannon entropy and $H(X\mid Y)$
for conditional entropy, using natural logarithms. Reversal symmetry and
the independence of $B$ and $D$ given $A,C$ imply
\[
             H(A\mid B,C,D)=H(D\mid A,C).
\]

Fix the last step $(C,D)$ of the sampled window. To estimate how much uncertainty remains
about $A$, we give each candidate $a$ a reference weight. For a specified
pair $aC$, the initial weight is half its load times the probability of
continuing from $C$ to $D$ after a segment from $a$ to $C$. The exchange argument
gives the same continuation law for a direct step and for a two-edge
segment whenever both occur with successors.

Observing $B$ rules out every candidate at or below $B$ in the order
at $C$. The entropy identity and chord saturation give a lower bound
on the expected logarithm of the remaining weight relative to half
the load on $CD$ (\lemref{lem:log}). A higher rank of $B$ excludes more candidates. Integrating the excluded weight over the rank of $B$
gives a complementary upper bound (\lemref{lem:integral}).

\paragraph{From windows to total load.}
For a missing pair, we use its cost in place of its load. If $h$ is the
total cost of the missing pairs, a first estimate gives
$\Lambda\le5T+3U+2h$. On complete inputs this already proves
approximation factors of eight and five. To improve these constants
we account for a path's last step, which consumes capacity but has no
successor. By allowing a marked segment to end at the last vertex,
we can reduce the reference weights and control the resulting loss
in the entropy lower bound (\lemref{lem:terminal}). A sharper estimate
of the rank integral then gives \thmref{thm:load},
\[
 \Lambda\le\alpha T+(1+\kappa)U+\kappa h,\qquad
 \alpha<3.326,\quad \kappa<1.848,\quad \alpha+1+\kappa<6.174 .
\]
For complete inputs, $h=0$. Taking $U=T$ for unrestricted repair and
$U=0$ for increase-only repair gives \thmref{thm:main}.

\paragraph{From whole paths to completion.}
Suppose every fully specified triangle is consistent. We use the
increase-only program on the original partial matrix, so the bound
above reduces to $\Lambda\le\alpha T+\kappa h$. To control $T$, sample
a whole path with probability $z_P/T$ when $T>0$.
In this new sample, let $A,B$ be the first two vertices and $C,F$
the last two. Local consistency forces at least three steps, so these
vertices are distinct. The pair $AC$ must be missing. Otherwise the triangle on $A,C,F$
would let us drop the final step without losing excess. The new top
edge $AC$ costs no capacity in the increase-only packing, so the
shorter path would contradict our choice of packing.

Now fix $A,C$ and exchange the last vertices of two paths, keeping
their entire prefixes. As before, entropy maximization makes $B$ and
$F$ conditionally independent given $A,C$. Reversal then yields
$H(A,B)\le H(A,C)$. The first step is subject to edge capacities,
whereas $AC$ ranges only over missing pairs. Comparing these entropies
gives $T\le h$ for all path lengths together (\lemref{lem:mass}).
Consequently $\Lambda\le(\alpha+\kappa)h$, which proves
\thmref{thm:completion}.

Finally, \eqref{eq:tri-summary} supplies $\Omega(\varepsilon n^2)$
edge-disjoint violated triangles on inputs far from the pseudometrics.
A uniform sample of $r\ge3$ vertices contains $\Omega(\varepsilon r^3/n)$
of these triangles in expectation. Two distinct triangles in the family
share at most one vertex. This controls the second moment and lets us
choose the sample size and number of repetitions in each regime
of~\eqref{eq:rate} (\pfref{sec:testing}).

\subsection{Related work}\label{sec:related}
\paragraph{Metric repair and metric nearness.}
Brickell, Dhillon, Sra, and Tropp~\cite{BDST} studied the metric nearness
problem under different norm objectives. Gilbert and Jain~\cite[Sections~IV.E and~V]{GJ}
proposed using $\ell_1$ minimization for sparse metric repair and evaluated
the approach experimentally. We prove that the union of the edit
sets of all exact optima of their $\ell_1$ program has size at most
$6.174$ times the minimum edit count (\thmref{thm:main}).

Fan, Raichel, and Van Buskirk~\cite{FRV} showed that the general and
increase-only variants of MVD are at least as hard to approximate as
Vertex Cover. By characterizing feasible sets of modified edges in
terms of unbalanced cycles, they obtained an $O(\Opt^{1/3})$-approximation
for both variants, with the optimum taken for the respective problem.
Cohen-Addad, Fan, Lee, and de Mesmay~\cite{CFLM} subsequently gave an
$O(\log n)$-approximation for MVD using a randomized pivot algorithm,
and showed that its analysis is tight. The linear kernel of
Bandyapadhyay et al.~\cite{BLL}, together with that algorithm, also gives
an $O(\log(1+\Opt))$-approximation when $\Opt>0$. Obtaining a
constant approximation for complete inputs remained an open
problem~\cite{CFLM,BLL}.

On graphs, only some distances are specified~\cite{FGRSV}. They admit
a pseudometric completion precisely when no specified cycle is
unbalanced~\cite{DMV}. Etgar, Gilbert, and Tucker-Foltz~\cite[Theorems~1.1 and~1.6]{EGT}
gave a pseudopolynomial algorithm for increase-only repair on graphs of
bounded treewidth with positive integral weights and proved strong
NP-hardness of general repair on grid graphs.

On a cycle of $r\ge3$ edges, let one edge have weight $r$ and all others
weight one. Decreasing the long edge by one makes completion possible.
So does decreasing it by $1/r$ and increasing each other edge by $1/r$.
Both minimize total absolute change, but the second edits all $r$ pairs.
Our analysis therefore accounts separately for missing distances.

\paragraph{Ultrametric and tree metric repair.}\label{sec:ultra}
Ultrametric Violation Distance (UMVD)~\cite{CFLM,CG} minimizes the number
of modified distances subject to the strong triangle inequalities
$\widehat w(ij)\le\max\{\widehat w(ik),\widehat w(kj)\}$.
For each $t\ge0$, the relation $\widehat w(ij)\le t$ is transitive
in an ultrametric. On partial inputs the obstruction to
ultrametric completion is a cycle with a unique largest edge~\cite{DP}.
Even a metric on a line can require many edits to become an ultrametric.
Among $n$ distinct points on the line, each triple has a unique longest pair. Since each pair
lies in $n-2$ triples, at least $\binom n3/(n-2)$ edits are needed
for $n\ge3$.

Cohen-Addad et al.~\cite{CFLM} gave a constant approximation for UMVD.
Charikar and Gao~\cite{CG} and An et al.~\cite{AKLL} obtained factors of
$5$, and the former also studied weighted and multipartite inputs.
Das, Kipouridis, and Spoerhase~\cite{DKS} gave a constant approximation
with lower bounds on distances. Lee and An~\cite{LA} obtained a factor
of $4$ with both lower and upper bounds, including unrestricted UMVD.
For tree metric repair, Kipouridis~\cite{Kip} showed how to turn a
$\rho$-approximation for unrestricted UMVD into a $6\rho$-approximation.
Using the reduction of~\cite{DKS}, Lee and An~\cite{LA} obtained a factor
of $20$, including inputs with lower bounds. For UMVD with edit budget
$k$, Fomin, Golovach, and More~\cite{FGM} gave a $9^k n^{O(1)}$-time
algorithm and an $O(k^2)$-point kernel, improved to at most $6k$ points
by~\cite[Corollary~6.1]{BLL} via rescaling~\cite{CFLM,BLL}.
The corresponding total-error objectives were studied in~\cite{AC,CDKPT,AKLL}.

\paragraph{Euclidean metric repair.}
Euclidean Metric Violation Distance (EMVD) asks for the fewest edits
that make the distances realizable by points in $\mathbb R^d$.
For each fixed $d$, Fan~\cite[Theorem~1]{Fan} gave a deterministic
efficient polynomial-time approximation scheme (EPTAS) for squared
distances. Independently, Bhore, Dey, de Mesmay, and
Newman~\cite[Theorem~1.1]{BDMN} gave a randomized polynomial-time
approximation scheme (PTAS) for ordinary distances. Squaring nonnegative distances preserves exactly which
pairs disagree with a given realization.

\paragraph{Metric testing.}\label{sec:testprior}
Parnas and Ron~\cite{PR} studied testing for several classes of metrics,
including ultrametrics and tree metrics. Bao, Kannan, and Waingarten~\cite{BKW}
gave an $O(n^{2/3}/\varepsilon^{4/3})$ query upper bound for general
metric testing. Tan and Teske~\cite[Theorems~6.8 and~6.12]{TT} obtained
matching nonadaptive bounds on $[1,C]$ for fixed $C>2$, sufficiently
large $n$, and $0<\varepsilon\le1/80$. Their lower bound also applies
to arbitrary nonnegative inputs.

The structural results behind their upper bound are especially relevant
here. For inputs in $[1,C]$, Tan and Teske~\cite[Theorem~5.13 and
Proposition~5.17]{TT} bounded the number of edits needed for completion
and related repair distance to edge-disjoint violated triangles. They
process the possible cycle lengths in increasing order. An unbalanced
cycle has fewer than $C$ non-top edges, so the constants depend on $C$.
We bound the total mass and load of a single packing over all lengths.
This gives uniform constants for arbitrary nonnegative distances,
including zeros, and extends the completion bound to product costs.

\section{Metric nearness and cycle packings}\label{sec:packing}
We express metric nearness as a covering problem on unbalanced cycles.
Its dual packs these cycles subject to edge capacities. We allow missing
distances and restrictions on which distances may decrease.

\subsection{The metric nearness program}\label{sec:algorithm}
Let $G=(V,E)$ be the complete graph on $n$ vertices. The input specifies
a nonnegative weight $w(e)$ for each edge of a subgraph $G_0=(V,E_0)$.
We call the pairs in $\hole=E\setminus E_0$ \emph{holes}.
Every specified weight may be increased, and weights on a designated
subset $\decr\subseteq E_0$ may also be decreased. Thus unrestricted repair
corresponds to $\decr=E_0$, and increase-only repair to $\decr=\varnothing$.

Each vertex $i$ has weight $a_i>0$, and the cost of modifying $ij$ is
$c_{ij}=a_i a_j$. For $S\subseteq E$, write
$c(S)=\sum_{e\in S}c_e$, and let $h=c(\hole)$. When $a_i=1$ for every $i$,
all pair costs are one and $h$ counts missing pairs. Only specified
distances contribute to the repair cost. Editing $e$ by an amount $t>0$
costs $c_e$ in the repair problem and $c_e t$ in the nearness problem.
Filling a hole is free in both problems.

The algorithm solves the metric nearness linear program~\cite{BDST,GJ}.
It assigns a distance $\widehat w(e)$ to every pair, including holes.
The vector $u\in\R^{E_0}$ bounds the absolute changes on specified
pairs. Let $\ind_{\{B\}}$ equal one if condition $B$ holds and zero otherwise.
\begin{equation}\label{eq:compact}
\begin{aligned}
 \text{minimize}\quad &\sum_{e\in E_0} c_e u_e\\
 \text{subject to}\quad &\widehat w\in\MET(V),\quad u\ge0,\\
 &w(e)-\ind_{\{e\in\decr\}}u_e\le \widehat w(e)\le w(e)+u_e
       &&(e\in E_0).
\end{aligned}
\end{equation}
Assigning a sufficiently large common distance to every pair gives a
feasible solution. Since $c_e>0$, every optimum satisfies
$u_e=|\widehat w(e)-w(e)|$ for $e\in E_0$.

For any $\decr\subseteq E_0$, write $\Sgeneral$ for the union of
$S(\widehat w)$ over all optima of~\eqref{eq:compact}. Thus
$S_{\!1,E_0}=\Sone$ and $S_{\!1,\varnothing}=\Sone^+$.

The algorithm returns any optimum of~\eqref{eq:compact}. With $O(n^2)$
variables, $3\binom{n}{3}$ triangle inequalities, and $O(n^2)$ other
constraints, the program can be solved exactly in polynomial time for
rational data~\cite{GLS}. An additive tolerance on the objective alone
cannot control the edit count. For example, adding an arbitrarily small
positive constant to every distance in the unit metric changes every
pair even though the optimum requires no edits.

\subsection{Covering unbalanced cycles}
Recall that unrestricted and increase-only repair require regular
and non-top covers of unbalanced cycles, respectively~\cite{FRV,FGRSV}.
We use the same family of cycles for fractional covering and metric nearness.

For any oriented simple path $P=(v_0,\ldots,v_k)$ in $G_0$, write
$k(P)=k$ for its number of steps, $E(P)$ for its edge set, and
$\mathrm{rev}(P)=(v_k,\ldots,v_0)$ for its reversal. A step is an
ordered pair of consecutive vertices. For $k\ge2$ and a specified
closing edge $t(P)=v_0v_k$, set $C(P)=E(P)\cup\{t(P)\}$ and define
\[
    s(P)=w(t(P))-\sum_{e\in E(P)} w(e),\qquad
    J(P)=E(P)\cup\bigl(\{t(P)\}\cap\decr\bigr).
\]
We call $s(P)$ the signed excess and $J(P)$ the \emph{charged set}.
When $s(P)>0$, the cycle $C(P)$ is unbalanced with top edge $t(P)$.
The top edge is charged exactly when it may be decreased. Write $\PP$
for the set of these positive-excess paths in both orientations.
These are the \emph{non-top paths} of the unbalanced cycles. Unless
indicated otherwise, sums over $P$ run over $\PP$.

Every feasible repair must modify an edge of $J(P)$ for each $P\in\PP$.
Let $\Opt_{\decr}$ be the minimum edit cost $c(S(\widehat w))$ among
repairs permitting decreases only on $\decr$. Assigning a nonnegative
variable $f_e$ to each $e\in E_0$ gives the fractional cover bound
\begin{equation}\label{eq:unit}
 L_{\decr}=\min\left\{\sum_{e\in E_0}c_e f_e\,\middle|\,
    f\ge0,\ \sum_{e\in J(P)}f_e\ge1\quad(P\in\PP)\right\}
 \le\Opt_{\decr}.
\end{equation}
For the current costs, $(L_{E_0},\Opt_{E_0})=(L,\Opt)$ and
$(L_{\varnothing},\Opt_{\varnothing})=(L^+,\Opt^+)$. Replacing the right-hand side
$1$ by $s(P)$ gives the constraints on the nearness error variables.

\begin{lemma}[Projection onto the error bounds]\label{lem:projection}
A vector $u\ge0$ extends to a feasible solution of~\eqref{eq:compact}
if and only if
\begin{equation}\label{eq:excess}
                 \sum_{e\in J(P)}u_e\ge s(P)\qquad(P\in\PP).
\end{equation}
\end{lemma}
\begin{proof}
For necessity, apply the bounds in~\eqref{eq:compact} to the path
inequality $\widehat w(t(P))\le\sum_{e\in E(P)}\widehat w(e)$.

Conversely, suppose $u$ satisfies~\eqref{eq:excess}. Give every edge
$e\in E_0$ length $w(e)+u_e$ and let $\widehat w(ij)$ be the shortest-path
distance between $i$ and $j$ within each connected component of $G_0$.
For a specified edge $ij$, the direct edge gives
$\widehat w(ij)\le w(ij)+u_{ij}$. For the lower bound, consider any
other simple path $P$ from $i$ to $j$. If $s(P)>0$, then~\eqref{eq:excess}
gives
\[
 \sum_{e\in E(P)}(w(e)+u_e)
 \ge w(ij)-\ind_{\{ij\in\decr\}}u_{ij}.
\]
If $s(P)\le0$, the same inequality follows from $u\ge0$. The direct edge
also satisfies the lower bound. Since the edge lengths are nonnegative,
a shortest path can always be chosen simple. Thus both bounds in
\eqref{eq:compact} hold on $E_0$.

For pairs in distinct components, use the largest component diameter
as a common distance, or one if all diameters vanish. This preserves
the triangle inequalities and gives the desired extension.
\end{proof}

This also proves the integral cycle-cover characterization~\cite{DMV,FRV,FGRSV}.
If $S\subseteq E_0$ meets $J(P)$ for every $P\in\PP$, set $u_e=W$
on $S$ and zero elsewhere,
where $W=\max(\{0\}\cup\{w(e):e\in E_0\})$. Since $s(P)\le W$, the
constraints~\eqref{eq:excess} hold, and \lemref{lem:projection} gives a repair
changing no specified edge outside $S$. Together with necessity, this
shows that the minimum integral cover has cost $\Opt_{\decr}$.

\subsection{Dual packings and the total load}\label{sec:selection}
By \lemref{lem:projection}, the nearness program is equivalent to
minimizing $\sum_{e\in E_0}c_e u_e$ over the inequalities~\eqref{eq:excess}
and $u\ge0$. Its dual is
\begin{equation}\label{eq:dual}
  \max_{z\ge0}\ \sum_{P\in\PP}s(P)z_P
  \quad\text{subject to}\quad
  \ell_e:=\sum_{P:\ e\in J(P)}z_P\le c_e\quad(e\in E_0).
\end{equation}
We view $z_P$ as the mass of $P$ in a fractional packing of unbalanced
cycles. Each such path uses capacity $z_P$ on every edge of $J(P)$.
We call $\ell_e$ the \emph{load} of $e$, and say that $e$ is
\emph{saturated} if $\ell_e=c_e$.

We choose a feasible packing $z$ by applying three criteria in order.
\begin{enumerate}[label=\rmfamily(\roman*)]
\item Maximize the objective in~\eqref{eq:dual}.
\item Among its maximizers, minimize
      $\displaystyle \Psi(z)=\sum_P(k(P)-3/2)z_P$.
\item Among the remaining packings, maximize
      $\displaystyle -\sum_P z_P\log z_P$.
\end{enumerate}
The third objective uses unnormalized masses, with $0\log0=0$. The feasible region is compact
because every path charges at least one edge. The first two
objectives are linear and select a nonempty compact convex face.
Strict concavity of the third objective therefore gives a unique
packing. Reversal of all paths preserves the constraints and objectives,
so $z_P=z_{\mathrm{rev}(P)}$. We say that $P$ is \emph{supported} if $z_P>0$.
The packing is used only in the analysis. The algorithm solves
the polynomial-size program~\eqref{eq:compact}.

Let $T$ be the total path mass, $U$ the mass of paths with charged top
edges, and $\Lambda$ the total load. A \emph{window} consists of four
consecutive vertices of $P$. Each path $P$ contributes $k(P)-2$ windows,
each of mass $z_P$. Let $Q$ be the total window mass. Then
\begin{equation}\label{eq:totals}
\begin{aligned}
 T&=\sum_P z_P, & U&=\sum_{P:t(P)\in\decr}z_P,\\
 \Lambda&=\sum_{e\in E_0}\ell_e=\sum_P k(P)z_P+U,
 &Q&=\sum_P(k(P)-2)z_P=\Lambda-2T-U .
\end{aligned}
\end{equation}

\begin{lemma}[Support and mass]\label{lem:support}
For the chosen packing,
\[
          c(\Sgeneral)\le \Lambda,\qquad T\le L_{\decr}\le\Opt_{\decr}.
\]
Moreover, every supported path is tight in every optimal weight function
$\widehat w$, that is,
$\widehat w(t(P))=\sum_{e\in E(P)}\widehat w(e)$.
\end{lemma}
\begin{proof}
Let $(\widehat w,u)$ be any optimal solution to~\eqref{eq:compact}.
Strong duality and \lemref{lem:projection} imply
\[
 0=\sum_{e\in E_0}(c_e-\ell_e)u_e+
   \sum_{P\in\PP}z_P\left(\sum_{e\in J(P)}u_e-s(P)\right).
\]
All terms are nonnegative, so $u_e>0$ implies $\ell_e=c_e$. Since the
primal optimum was arbitrary, the same packing saturates every edge
in $\Sgeneral$, giving $c(\Sgeneral)\le\Lambda$.

For a supported path $P$, complementary slackness gives equality in
\eqref{eq:excess}. The triangle inequalities and the error bounds give
\[
 s(P)\le w(t(P))-\widehat w(t(P))
                 +\sum_{e\in E(P)}(\widehat w(e)-w(e))
       \le\sum_{e\in J(P)}u_e .
\]
Thus both inequalities are equalities. The first equality is exactly
the asserted tightness of $P$. Finally, for any feasible fractional
cover $f$ in~\eqref{eq:unit}, multiplying each covering inequality by
$z_P$ and summing over $P$ yields
$T\le\sum_{e\in E_0}\ell_e f_e\le\sum_{e\in E_0}c_e f_e$.
Minimizing over $f$ proves the remaining bound.
\end{proof}

By \lemref{lem:support}, it suffices to bound the total load in terms of
$T$ and the hole cost $h$. Separating the contribution $U$ of top edges
will give a better bound for increase-only repair.

\begin{theorem}[Total load bound]\label{thm:load}
For the constants $v,\alpha,\kappa$ from \pfref{sec:results}, use the notation
\begin{equation}\label{eq:constants}
 v=\log(3/2),\quad \lambda=\log 3,\quad \beta=12/25,\quad
 \phi=v-1-\log v,\qquad
 \alpha=2+\frac{\phi+\beta}{1-v},\quad \kappa=\frac{\lambda}{1-v}.
\end{equation}
The chosen packing on any specified graph satisfies
\begin{equation}\label{eq:load}
        \Lambda\le\alpha T+(1+\kappa)U+\kappa h .
\end{equation}
Here $\alpha<3.326$, $\kappa<1.848$, and $\alpha+1+\kappa<6.174$.
\end{theorem}

For complete inputs, $h=0$ and $U\le T$. Thus \lemref{lem:support} and
the theorem give
\[
 c(\Sgeneral)\le \Lambda\le(\alpha+1+\kappa)T
       \le(\alpha+1+\kappa)L_{\decr}.
\]
For $\decr=E_0$ this bounds $c(\Sone)$. For $\decr=\varnothing$,
$U=0$ and $c(\Sone^+)\le\alpha L^+$. Thus \thmref{thm:load} implies \thmref{thm:main}. The constants
in~\eqref{eq:constants} arise from the estimates in \pfref{sec:scalar}.

If $Q=0$, then $\Lambda=2T+U$ proves~\eqref{eq:load} directly. For the
case $Q>0$, we derive three properties of the chosen packing that will
allow us to bound $Q$ in the next section.

\subsection{Splitting unbalanced cycles}\label{sec:exchange}
As in~\cite{FRV}, a chord connects two nonconsecutive vertices of a
cycle. By a chord of $P\in\PP$ we mean a chord of $C(P)$.

\begin{lemma}\label{lem:chord}
If $P$ is supported, every specified chord of $P$ is saturated.
\end{lemma}
\begin{proof}
Let $P=(v_0,\ldots,v_k)$ and let $v_iv_j$ be a specified chord with
$2\le j-i\le k-1$. The chord splits the cycle into two smaller cycles.
Let $P_1$ be the subpath from $v_i$ to $v_j$, with the chord as its
closing edge, and let $P_2$ be obtained from $P$ by replacing that
subpath by the chord. The two occurrences of the chord cancel in the
sum of the signed excesses. Hence
\[
       s(P_1)+s(P_2)=s(P),\qquad k(P_1)+k(P_2)=k(P)+1.
\]
Suppose the chord $e=v_iv_j$ is not saturated. Choose
$0<\xi\le\min\{z_P,(c_e-\ell_e)/2\}$. Remove mass $\xi$ from $P$
and add $\xi$ to each child of positive excess. Only the load on $e$
can increase, by at most $2\xi$, so this is feasible.
If one child has negative excess, discarding it strictly improves the first objective. Otherwise,
the first objective is unchanged. If both children were retained,
the change in $\Psi$ per unit of transferred mass would be
\[
            (k+1-3)-(k-3/2)=-1/2 .
\]
Each child has at least two path edges and thus a positive penalty.
Discarding a zero-excess child can only decrease $\Psi$ further.
In either case we contradict the choice of $z$.
\end{proof}

\subsection{Exchanging path segments}\label{sec:exchangeproof}
We show that supported paths can exchange short segments with common
endpoints. The entropy criterion then makes the segment independent
of the rest of the path given those endpoints.

\paragraph{Entropy.}
For a finite distribution $\pi$, write
$H(\pi)=-\sum_{\pi_i>0}\pi_i\log\pi_i$, using natural logarithms.
Write $H(X)$ for the entropy of the law of $X$ and
$H(X\mid Y)=H(X,Y)-H(Y)$ for conditional entropy.
For weights $r_i\ge0$ positive on the support of $\pi$,
Jensen's inequality gives
\begin{equation}\label{eq:gibbs}
 H(\pi)+\sum_{\pi_i>0}\pi_i\log r_i
 =\sum_{\pi_i>0}\pi_i\log(r_i/\pi_i)
 \le \log\sum_{\pi_i>0}r_i\le\log\sum_i r_i .
\end{equation}
Equality throughout holds exactly when $\pi$ is proportional to $r$.
In particular, $H(X,Y)\le H(X)+H(Y)$ and
$H(X\mid Y,Z)\le H(X\mid Z)$, with equality precisely under independence
and conditional independence, respectively.

\begin{figure}[!htbp]
\centering
\begin{tikzpicture}[x=1cm,y=1cm,>=Stealth,
 point/.style={circle,fill=ink,inner sep=1.7pt},
 ext/.style={line width=.85pt,draw=slate},
 seg/.style={line width=1.3pt,draw=sea},
 short/.style={line width=1.3pt,draw=brick}]
\foreach \x/\t in {0/0,7.2/1}{
 \begin{scope}[shift={(\x,0)}]
 \foreach \y/\f/\r in {0/{u}/{d},-1.26/{u'}/{d'}}{
  \draw[ext] (0,\y)--(1.39,\y) (3.61,\y)--(5,\y);
  \node[point,label=below:{$\f$}] at (0,\y){};
  \node[point,label=below:{$\r$}] at (5,\y){};
  \node[point,label=below:{$a$}] at (1.39,\y){};
  \node[point,label=below:{$c$}] at (3.61,\y){};
 }
 \pgfmathsetmacro{\up}{-1.26*\t}
 \pgfmathsetmacro{\down}{-1.26*(1-\t)}
 \draw[seg] (1.39,\up)--(2.5,\up+.52)--(3.61,\up);
 \node[point,label=above:{$b$}] at (2.5,\up+.52){};
 \draw[short] (1.39,\down)--(3.61,\down);
 \end{scope}
}
\draw[<->,line width=.85pt,ink] (5.43,-.6)--(6.77,-.6);
\end{tikzpicture}
\caption{Exchanging a two-edge segment with a direct edge. Gray lines
denote the unchanged exteriors. The closing edges, omitted here, stay with
the exteriors. Either prefix may be empty. The same exchange is valid
with an empty suffix if the corresponding prefix is nonempty.}
\label{fig:exchange}
\end{figure}
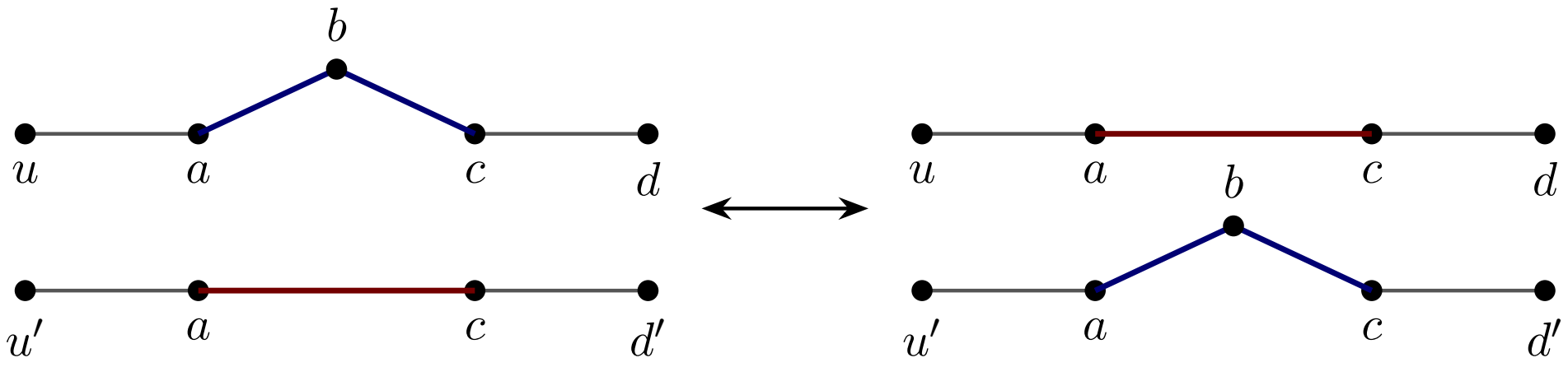

\paragraph{Marked paths.}
Fix an ordered pair $(a,c)$ of distinct vertices. In each $P\in\PP$,
mark a one- or two-edge segment from $a$ to $c$ if it occurs and at
least one non-top edge lies outside it. Write $I$ for the marked
segment and $O$ for its \emph{exterior}, consisting of the prefix
through $a$ and the suffix from $c$. Either part may have zero edges,
but together they contain at least one. The exterior determines the
endpoints and closing edge of the full path.

Each simple path has at most one such mark for $(a,c)$. Form a matrix
$Z$ with rows indexed by segments $I$ and columns by exteriors $O$.
Set $Z_{I,O}=z_P$ if the combination gives a path $P\in\PP$ and
$Z_{I,O}=0$ otherwise. If $ac$ is a hole, there may still be two-edge
rows even though the one-edge row is absent.

\begin{lemma}[Exchange and independence]\label{lem:exchange}
For fixed $(a,c)$, every row of positive mass and every column of
positive mass meet in a positive entry. If $Z_*=\sum_{I,O}Z_{I,O}>0$, then
\[
         Z_{I,O}=\frac{(\sum_{O'}Z_{I,O'})(\sum_{I'}Z_{I',O})}{Z_*}.
\]
Thus the segment and the exterior are independent under the normalized
marked masses.
\end{lemma}
\begin{proof}
We first show that any row and column of positive mass give a path
in $\PP$. If their common entry is positive this is immediate.
Otherwise take positive entries $(I,O)$ and $(I',O')$ in the given
row and column, respectively. Exchange the segments to form walks
$(I,O')$ and $(I',O)$ as in Figure~\ref{fig:exchange}. Each walk retains
the endpoints and closing edge of its exterior and has at least two steps.

For a walk $W=(u_0,\ldots,u_r)$ with distinct endpoints and a specified
closing pair, put $k(W)=r$, $t(W)=u_0u_r$ and
$s(W)=w(t(W))-\sum_{j=1}^{r}w(u_{j-1}u_j)$.
If $m_e(W)$ counts traversals of $e$, the charge per unit mass on $e$
is $m_e(W)+\ind_{\{e=t(W),\,e\in\decr\}}$. With this convention,
the exchange preserves the combined loads, signed excess, and penalty.

Remove a sufficiently small equal mass from the two original paths. Before assigning
these masses to the exchanged walks, discard any walk of nonpositive
excess and erase closed subwalks from the others until they are simple.
Erasure can only reduce loads and cannot decrease excess, since the
weights are nonnegative. Each surviving path has distinct endpoints
and at least two steps, since a single step would give zero excess.
The resulting packing is therefore feasible.

Discarding a negative-excess walk or erasing a closed subwalk of
positive weight would strictly improve the first objective. If that
objective is unchanged, discarding a zero-excess walk saves at least
$1/2$ in penalty per unit mass. Erasing a nonempty closed subwalk of
total weight zero saves exactly its number of steps per unit mass. Either
operation would strictly decrease $\Psi$. Optimality thus forces both
exchanged walks to be simple paths of positive excess.

For $Z_*>0$, consider replacing the marked block by the product of its
normalized marginals, scaled to total mass $Z_*$. The uniqueness of
the mark ensures that distinct positive entries correspond to distinct
paths even after replacement. The non-top edge counts are sums of a
segment term and an exterior term, and the closing edge depends only
on the exterior. The signed excess and the penalty have the same
additive decomposition. Hence preserving the row and column sums
preserves the loads and the first two objectives.

Normalize the original block by $\pi_{I,O}=Z_{I,O}/Z_*$. Its contribution
to the third objective is
\[
 -\sum_{I,O}Z_{I,O}\log Z_{I,O}
       =-Z_*\log Z_*+Z_* H(\pi)
       \le -Z_*\log Z_*+Z_*\bigl(H(I)+H(O)\bigr).
\]
Here $I,O$ denote the random segment and exterior under $\pi$.
The product replacement attains equality, which by~\eqref{eq:gibbs}
occurs only when the segment and exterior are independent. Optimality
of $z$ for the third objective therefore gives the claimed product form.
\end{proof}

The exterior must contain at least one edge to ensure positive penalty after exchange.
Replacing an entire two-edge path by its closing edge would leave a
single step of zero excess and penalty $-1/2$. An empty suffix is
allowed when the prefix is nonempty, a case we need for terminal
edges in \pfref{sec:sharp}.

\subsection{Ordering the vertices}
\lemref{lem:exchange} permits a direct edge to be replaced
by a two-edge segment while preserving its exterior. The simplicity of
supported paths imposes a useful restriction on the possible replacements.

\begin{lemma}[Order at a vertex]\label{lem:order}
For each $c$ there is a strict total order $\succ_c$ on $V$ such that
$a\succ_c b$ whenever $a,b,c,d$ occur consecutively along a supported
non-top path, for any $d$.
\end{lemma}
\begin{proof}
Fix $c$. Form a directed graph on $V$ by adding an arc $a\to b$ whenever
a supported path contains consecutive vertices $a,b,c,d$ for some $d$.
Suppose that this graph contains a directed cycle
$u_0\to u_1\to\cdots\to u_j=u_0$.

Start with a supported path containing $u_0,u_1,c,d$. Suppose we have
obtained a supported path containing $u_0,\ldots,u_i,c,d$ for $1\le i<j$.
The arc $u_i\to u_{i+1}$ provides a supported path containing the segment
$(u_i,u_{i+1},c)$ with a successor. Both this segment and the step
$(u_i,c)$ in the current path have nonempty exteriors. By
\lemref{lem:exchange}, replacing that step by the segment preserves
support and leaves the prefix and suffix unchanged. Iteration thus
gives a supported path containing $u_0,\ldots,u_j,c,d$. Since
$u_j=u_0$, this contradicts simplicity.
The directed graph is therefore acyclic. Take a topological ordering
of its vertices, declaring earlier vertices larger in $\succ_c$.
\end{proof}

Fix one such order for every $c$, and write $a\preceq_c b$ if $a=b$ or
$b\succ_c a$. Thus in any window $(a,b,c,d)$ of a supported path, its first
vertex must precede $b$ in the order $\succ_c$. In the next section we
combine this restriction with chord saturation and the exchange lemma
to bound the total window mass $Q$ and hence the total load $\Lambda$.

\section{Constant-factor approximation}\label{sec:entropy}
By~\eqref{eq:totals}, proving \thmref{thm:load} amounts to bounding the
total window mass $Q$. We may assume $Q>0$, since otherwise $\Lambda=2T+U$.
In a window $(a,b,c,d)$, the order at $c$ rules out every candidate
first vertex at or below $b$. We assign weights to the remaining candidates
and bound their total weight in two ways. Entropy gives a lower bound
on its expected logarithm, while the rank of $b$ gives an upper bound.
Comparing the bounds controls $Q$. The table previews the notation
defined below. Subscripts $ac$ in this table refer to ordered pairs
$(a,c)$ with $a\ne c$. Apart from the symmetric weights $g_{ac}$, the quantities
can depend on the orientation.

\begin{center}
\small
\begin{tabular}{@{}ll@{}}
\toprule
Notation & Meaning for an ordered pair $(a,c)$\\
\midrule
$g_{ac}$ & Half the load on $ac$, or half its cost if it is missing\\
$m_{ac},\ \rho_{ac}$ & Mass of one- and two-edge segments from $a$ to $c$ with a successor\\
$K(d\mid a,c)$ & Probability that the next vertex after such a segment is $d$\\
$\theta_{ac}$ & Fraction of $g_{ac}$ used to assign reference weights\\
$g_{ac}\eta_{ac}$ & Residual reference weight on $(a,c)$ when $g_{ac}>0$\\
$\sigma_{ac}$ & Mass of final two-step segments from $a$ to $c$ with a nonempty prefix\\
$g_{ac}x_{ac},\ g_{ac}y_{ac}$ & Mass of steps $(a,c)$ in positions $\ge 3$ and in position $2$\\
$g_{ac}p_{ac},\ g_{ac}\tau_{ac}$ & Mass of steps $(a,c)$ with and without a successor\\
\bottomrule
\end{tabular}
\end{center}

\subsection{Windows and continuations}
For a supported path $P=(v_0,\ldots,v_k)$, give each of its $k-2$ windows
$(v_i,v_{i+1},v_{i+2},v_{i+3})$, $0\le i\le k-3$, mass $z_P$. Sample $(P,i)$
with probability $z_P/Q$, and write $\Law$ for the resulting distribution
of $(A,B,C,D)=(v_i,v_{i+1},v_{i+2},v_{i+3})$. By reversal symmetry,
$(D,C,B,A)$ has the same law. In this section, $\E$ and $H$ refer to
the window distribution unless otherwise indicated.

Condition on $A=a,C=c$ with positive probability. In the matrix of
\lemref{lem:exchange}, keep the rows for two-edge segments from $a$ to $c$
and the columns with a nonempty suffix after $c$. Since the paths are
simple, each path in this submatrix contributes exactly one eligible
window of mass $z_P$. Normalizing the submatrix therefore gives the
conditional law of the marked paths, with no extra factor of $k-2$.
Restricting rows and columns separately preserves independence, so
$B$ and $D$ are conditionally independent given $A,C$. Hence
\begin{equation}\label{eq:preview}
 H(A\mid B,C,D)=H(D\mid A,B,C)=H(D\mid A,C),
\end{equation}
by reversal and conditional independence, respectively.

Recall that $ac$ is unordered. The ordered pair $(a,c)$ is a step
of a particular path only if that path traverses it.
Let $m(a,c,d)$ be the total mass of occurrences of consecutive vertices
$a,c,d$ in non-top paths, and let $m_{ac}=\sum_d m(a,c,d)$. Thus $m_{ac}$
counts steps $(a,c)$ with a successor, including steps at the start of a
path. A triple with repeated vertices has zero mass. All sums over ordered
pairs in this section use distinct endpoints.

For $a\ne c$, consider all one- and two-edge marks from $a$ to $c$ with
a successor. When their mass is positive, let $K(d\mid a,c)$ be the
probability that $d$ follows $c$ under their normalized masses. If their total mass is zero, take
$K(\cdot\mid a,c)$ uniform on $V\setminus\{c\}$. By \lemref{lem:exchange},
conditioning further on either segment length of positive mass preserves
the law of the successor. Thus
\begin{equation}\label{eq:kernel}
   m(a,c,d)=m_{ac}K(d\mid a,c),\qquad
   \Law(D=d\mid A=a,C=c)=K(d\mid a,c),
\end{equation}
where the first identity holds even when $m_{ac}=0$ and the second
applies whenever $\Law(A=a,C=c)>0$.

\paragraph{Directed mass.}
Split the load of each specified pair and the cost of each hole equally
between its two orientations. For $a\ne c$ let
\begin{equation}\label{eq:proxy}
 g_{ac}=g_{ca}=
 \begin{cases}
    \ell_{ac}/2 & ac\in E_0,\\
    c_{ac}/2 & ac\in\hole.
 \end{cases}
 \qquad \sum_{a,c}g_{ac}=\Lambda+h .
\end{equation}
Set $g_{cc}=0$. By reversal, the two orientations of a non-top edge have
equal mass. The load may also count uses as a charged top edge, so the
mass of all non-top steps from $a$ to $c$ is at most $g_{ac}$.
In particular, $m_{ac}\le g_{ac}$.

In every sampled window, $AC$ is a chord of its cycle. By
\lemref{lem:chord}, it is either saturated or missing, so
$g_{AC}=c_{AC}/2$. The sampled step $(C,D)$ has positive mass, hence
$0<g_{CD}\le c_{CD}/2$. Since $c_{ij}=a_i a_j$ and $A,D$ have the same
marginal distribution,
\begin{equation}\label{eq:product}
 \E\log g_{AC}=\E\log(c_{AC}/2)
             =\E\log(c_{CD}/2)\ge \E\log g_{CD}.
\end{equation}
Indeed, $\log(c_{AC}/2)=\log a_A+\log a_C-\log 2$, so replacing $A$ by
$D$ preserves its expectation without requiring independence of the
vertices. This is the only place in the load bound where we use the
product form of the costs.

\subsection{Reference weights and the strict order}
We distribute a fraction $\theta_{ac}$ of $g_{ac}$ among possible
successors according to $K(\cdot\mid a,c)$. The resulting weights must
cover all actual triples and be positive on every sampled window.
Let $\rho_{ac}=Q\Law(A=a,C=c)$ be the mass of two-edge segments from $a$
to $c$ with a successor. For each ordered pair choose a multiplier
$\theta_{ac}\in[0,1]$ satisfying $g_{ac}\theta_{ac}\ge m_{ac}$ and
$\theta_{ac}>0$ whenever $\rho_{ac}>0$. At $g_{ac}=0$ set $\theta_{ac}=1$.
Taking every multiplier equal to one always works. Set $r(c,c,d)=0$
and define the other weights by
\[
  r(a,c,d)=g_{ac}\theta_{ac}K(d\mid a,c),\qquad
  R_{cd}=\sum_a r(a,c,d),\qquad
  R_{cd}^{>b}=\sum_{a\succ_c b}r(a,c,d).
\]
Thus $R_{cd}$ is the total reference weight of triples ending in the
step $(c,d)$, and $R_{cd}^{>b}$ is the part coming from vertices above
$b$ in the order $\succ_c$. By~\eqref{eq:kernel} and the choice of the
multipliers, $r(a,c,d)\ge m(a,c,d)$ for every triple.

The next lemma compares the reference weight above $B$ with half the
load on $CD$. Reducing the multipliers incurs a logarithmic loss.

\begin{lemma}[Predecessor weights]\label{lem:log}
With $\Delta=\sum_{\rho_{ac}>0}\rho_{ac}(-\log \theta_{ac})$,
\begin{equation}\label{eq:log}
          -\Delta\le Q\,\E\log\frac{R_{CD}^{>B}}{g_{CD}} .
\end{equation}
\end{lemma}
\begin{proof}
Fix $B=b,C=c,D=d$ with positive probability. Then $A$ lies in
$\{a:a\succ_c b\}$ by
\lemref{lem:order}. For each $a$ in this support, $g_{ac}=c_{ac}/2>0$,
$\rho_{ac}>0$, and $K(d\mid a,c)>0$ by~\eqref{eq:kernel}.
Thus $r(a,c,d)>0$.
Apply~\eqref{eq:gibbs} to the conditional distribution of $A$ with these
weights and average over $B,C,D$ to obtain
\begin{align*}
 \E\log R_{CD}^{>B}
 &\ge H(A\mid B,C,D)+\E\log r(A,C,D)\\
 &=H(A\mid B,C,D)+\E\log(g_{AC}\theta_{AC})-H(D\mid A,C)\\
 &=\E\log g_{AC}-\Delta/Q .
\end{align*}
For the second line, use $\E\log K(D\mid A,C)=-H(D\mid A,C)$, which
follows from~\eqref{eq:kernel}. The two conditional entropies cancel
by~\eqref{eq:preview}, and the definition of $\rho_{ac}$ gives
$\E\log\theta_{AC}=-\Delta/Q$. Subtracting $\E\log g_{CD}$ and applying
\eqref{eq:product} proves the lemma.
\end{proof}

\subsection{Step positions and predecessor ranks}
Every step from the third onward ends exactly one window. The second
step has a predecessor but ends no window. To bound the expectation
in~\eqref{eq:log}, we keep these contributions separate.
For $g_{cd}>0$ define $x_{cd},y_{cd},\eta_{cd}$ by
\begin{align}
 g_{cd} x_{cd}&=Q\,\Law(C=c,D=d)
           &&\text{(steps in positions at least three)},\notag\\
 g_{cd} y_{cd}&=\sum_{P:\,(v_1,v_2)=(c,d)}z_P
           &&\text{(steps in position two)},\label{eq:xy}\\
 g_{cd} \eta_{cd}&=R_{cd}-g_{cd}(x_{cd}+y_{cd})
           &&\text{(remaining reference weight)}.\notag
\end{align}
When $g_{cd}=0$, set all three quantities to zero.

Counting steps $(c,d)$ with a predecessor gives
$g_{cd}(x_{cd}+y_{cd})=\sum_a m(a,c,d)$. This sum is at most both
$R_{cd}$, since $r\ge m$, and $g_{cd}$, by reversal. Hence
$\eta_{cd}\ge0$ and $x_{cd}+y_{cd}\le1$.
Each path contributes one second step, and the steps ending windows
have total mass $Q$. Using~\eqref{eq:totals} and~\eqref{eq:proxy},
we obtain the three bounds
\begin{equation}\label{eq:budget}
 \sum_{c,d}g_{cd}x_{cd}=Q,\quad \sum_{c,d}g_{cd}y_{cd}=T,\quad
 \sum_{c,d}g_{cd}\eta_{cd}\le T+U+h-\sum_{c,d}g_{cd}(1-\theta_{cd}) .
\end{equation}
Indeed, $\sum_{c,d}R_{cd}=\sum_{a,c}g_{ac}\theta_{ac}$ and
$Q+T=\Lambda-T-U$. The last inequality can be strict because the sum
on the left omits any $R_{cd}>0$ at pairs with $g_{cd}=0$.

The order $\succ_c$ now gives an integral bound on the remaining
reference weight.

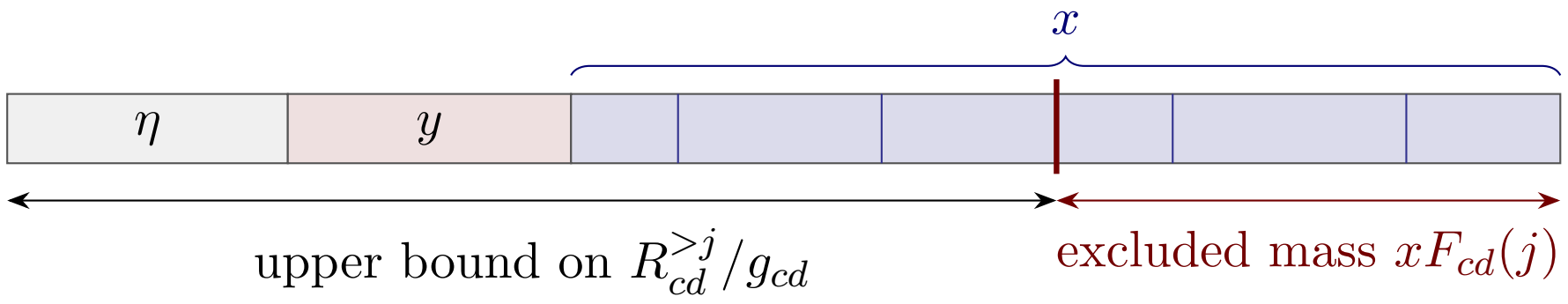
\begin{figure}[t]
\centering
\begin{tikzpicture}[x=.98cm,y=1cm]
 \draw[draw=slate,fill=slate!9] (0,0) rectangle (2.15,.52);
 \draw[draw=slate,fill=brick!12] (2.15,0) rectangle (4.32,.52);
 \draw[draw=slate,fill=sea!14] (4.32,0) rectangle (11.9,.52);
 \foreach \p in {5.14,6.7,8.04,8.93,10.72}{\draw[sea!80] (\p,0)--(\p,.52);}
 \node at (1.075,.26){$\eta$};
 \node at (3.235,.26){$y$};
 \draw[decorate,decoration={brace,amplitude=4pt},sea]
  (4.32,.66)--(11.90,.66) node[midway,above=5pt] {$x$};
 \draw[very thick,brick] (8.04,-.08)--(8.04,.63);
 \draw[<->,brick,>=Stealth] (8.04,-.28)--(11.9,-.28)
  node[midway,below=2pt] {excluded mass $xF_{cd}(j)$};
 \draw[<->,ink,>=Stealth] (0,-.28)--(8.04,-.28)
  node[midway,below=2pt] {upper bound on $R_{cd}^{>j}/g_{cd}$};
\end{tikzpicture}
\caption{Reference weight for windows ending in the step $(c,d)$, in units of $g_{cd}$.
The intervals within $x$ are ordered by decreasing predecessor rank. When $B=j$,
the interval of $j$ and all intervals to its right are excluded.
The proof leaves the portions $\eta$ and $y$ available in full.}
\label{fig:rank}
\end{figure}

\begin{lemma}[Integration over ranks]\label{lem:integral}
For $\eta,x,y\ge0$, define $\mathcal I(\eta,x,y)=\int_{\eta+y}^{\eta+y+x}\log t\,\dif t$, understood as zero
if $x=0$ and as an improper integral if its lower limit is zero. Then
\begin{equation}\label{eq:integral}
              -\Delta\le\sum_{c,d}g_{cd}\mathcal I(\eta_{cd},x_{cd},y_{cd}).
\end{equation}
\end{lemma}
\begin{proof}
Fix $c,d$ with $x=x_{cd}>0$, and write $y=y_{cd}$ and $\eta=\eta_{cd}$.
Let $F_{cd}(j)=\Law(B\preceq_c j\mid C=c,D=d)$ be the cumulative
distribution of $B$ in the order at $c$. Every occurrence of a triple
$a,c,d$ with a preceding vertex gives a window with $B=a,C=c,D=d$.
Since $r(a,c,d)$ dominates the mass of all occurrences of the triple,
we have, for any vertex $j$,
\[
 \sum_{a\preceq_c j}r(a,c,d)
 \ \ge\ Q\Law(B\preceq_c j,C=c,D=d)
 \ =\ g_{cd}xF_{cd}(j).
\]
The weight $R_{cd}^{>j}$ excludes all these candidates, including $a=j$. Subtracting the above bound from
$R_{cd}=g_{cd}(\eta+y+x)$ yields
\[
     \frac{R_{cd}^{>j}}{g_{cd}}
      \le \eta+y+x-xF_{cd}(j).
\]
Figure~\ref{fig:rank} illustrates the excluded weight. To sample $B$
conditionally on $C=c,D=d$, draw $u$ uniformly in $(0,1)$ and take
the least $j$ in the order $\preceq_c$ with $F_{cd}(j)\ge u$.
Thus $F_{cd}(B)\ge u$, even at an atom. Since the logarithm
is increasing, the contribution of the step $(c,d)$ to the right side
of~\eqref{eq:log} is at most
\[
    g_{cd}x\int_0^1\log(\eta+y+x-xu)\,\dif u
         =g_{cd}\mathcal I(\eta,x,y),
\]
where we used $Q\Law(C=c,D=d)=g_{cd}x$.
Pairs with $x_{cd}=0$ have no contribution. Summing over all pairs and
using \lemref{lem:log} proves the claim.
\end{proof}

\subsection{A first bound on the approximation ratio}\label{sec:firstbound}
Take $\theta_{ac}=1$ for all pairs, so $\Delta=0$. Integrating
$\log t\le t-1$ and using $x+y\le1$ gives
\[
 \mathcal I(\eta,x,y)\le x\eta+xy+x^2/2-x
      \le \eta-x/2+y/2 .
\]
For the last step, use $x\eta\le\eta$ and
$2xy+x^2\le(x+y)^2\le x+y$. Summing with
\eqref{eq:budget} and~\eqref{eq:integral} gives
\[
  0\le\sum_{c,d}g_{cd}\mathcal I(\eta_{cd},x_{cd},y_{cd})
     \le T+U+h-Q/2+T/2 .
\]
Thus $Q\le3T+2U+2h$ and $\Lambda\le5T+3U+2h$. For complete
inputs ($h=0$), this proves factors eight ($U=T$) and five ($U=0$)
by \lemref{lem:support}. We improve both factors by accounting for
terminal steps and sharpening the integral bound.

\subsection{Accounting for terminal edges}\label{sec:sharp}
A terminal step is the last step of a whole path. A terminal step $(a,c)$
contributes to $g_{ac}$ and has no successor.
We can therefore reduce $\theta_{ac}$ to improve~\eqref{eq:budget}.
Marks with empty suffixes let us bound the resulting loss $\Delta$.

\paragraph{Steps with and without successors.}
For $g_{ac}>0$ define
\[
 p_{ac}=\frac{m_{ac}}{g_{ac}},\qquad
 \tau_{ac}=\frac{\text{mass of paths with terminal step }(a,c)}{g_{ac}} .
\]
Set both quantities to zero when $g_{ac}=0$. Since the combined mass of
steps with and without a successor is at most $g_{ac}$, and each path
has exactly one last step, we have
\begin{equation}\label{eq:terminal}
  p_{ac}+\tau_{ac}\le1,\qquad
  \sum_{a,c}g_{ac}\tau_{ac}=T,\qquad
  p_{ac}=x_{ca}+y_{ca}.
\end{equation}
Reversal gives the last identity by mapping each step $(a,c)$ with
a successor to a step $(c,a)$ with a predecessor.

Let $\sigma_{ac}$ be the mass of paths with at least three non-top
edges whose final two steps go from $a$ to $c$. The length restriction
ensures a nonempty exterior for \lemref{lem:exchange}. Each such path
is counted once, so $\sum_{a,c}\sigma_{ac}\le T$.

\begin{lemma}[Terminal marks]\label{lem:terminal}
For every ordered pair, $\tau_{ac}\rho_{ac}=p_{ac}\sigma_{ac}$.
\end{lemma}
\begin{proof}
Fix $a,c$ with $g_{ac}>0$. In the matrix of \lemref{lem:exchange},
keep the rows for one- and two-edge segments and group them by length.
Group the columns by whether the suffix after $c$ is nonempty.
The four masses are
\[
\begin{array}{c|cc}
   &\text{successor present}&\text{no successor}\\ \hline
  \text{one step}&g_{ac}p_{ac}&g_{ac}\tau_{ac}\\
  \text{two steps}&\rho_{ac}&\sigma_{ac}
\end{array}
\]
A two-edge path with last step $(a,c)$ contributes to the top right entry.
The bottom right entry excludes all two-edge paths because marking
an entire path would leave an empty exterior. Independence of the segment and
the exterior gives determinant zero, including when a row or column
vanishes. Dividing by $g_{ac}$ proves the claim. For $g_{ac}=0$,
both $p_{ac}$ and $\tau_{ac}$ vanish by definition.
\end{proof}

For $p_{ac}>0$, \lemref{lem:terminal} gives
$\rho_{ac}\tau_{ac}/p_{ac}=\sigma_{ac}$. Thus choosing
$-\log\theta_{ac}\le\beta\tau_{ac}/p_{ac}$ limits the loss at this pair
to $\beta\sigma_{ac}$. We also require $\theta_{ac}\ge p_{ac}$ to dominate
the mass of actual triples. Recall that $\beta=12/25$. For $p,\tau\ge0$
with $p+\tau\le1$, define
\begin{equation}\label{eq:mult}
 \theta(p,\tau)=
 \begin{cases}
 \max\{p,\exp(-\beta\tau/p)\} & p>0,\\
 0 &p=0,\ \tau>0,\\
 1 &p=\tau=0,
 \end{cases}
 \qquad \theta_{ac}=\theta(p_{ac},\tau_{ac}).
\end{equation}
This is an admissible choice for \lemref{lem:log}. Indeed, $\theta_{ac}$
lies in $[0,1]$ and is at least $p_{ac}$. If $p_{ac}=0$ and
$\rho_{ac}>0$, then \lemref{lem:terminal} forces $\tau_{ac}=0$, so
$\theta_{ac}=1$. If $g_{ac}=0$, then $p_{ac}=\tau_{ac}=0$ and
$\theta_{ac}=1$ as required. Finally the exponential bound, together with
\lemref{lem:terminal}, yields
\begin{equation}\label{eq:loss}
 \Delta\le\sum_{p_{ac}>0}\beta\rho_{ac}\frac{\tau_{ac}}{p_{ac}}
       \le\beta\sum_{a,c}\sigma_{ac}\le\beta T .
\end{equation}
This bounds the loss by a constant times the total path mass, regardless
of the path lengths.

\subsection{A sharper estimate for the rank integral}\label{sec:scalar}
We bound $\mathcal I(\eta,x,y)$ from above by a linear function minus a
nonnegative term depending only on $s=x+y$. The linear terms can be
summed using~\eqref{eq:budget}, while the remainder can be combined
with the multipliers via the reversal identity~\eqref{eq:terminal}.

Recall $v=\log(3/2)$, $\lambda=\log 3$, and $\phi=v-1-\log v$ from
\eqref{eq:constants}. Define $L_0:[0,1]\to\R$ by
\[
  L_0(s)=
  \begin{cases}
     \phi s & 0\le s\le v,\\
     -s\log s-v(1-s) & v\le s\le1 .
  \end{cases}
\]
The two expressions agree at $s=v$. Since $\phi>0$ and the second
branch is concave with endpoint values $\phi v$ and zero, $L_0$ is
nonnegative.

\begin{lemma}[The rank integral with slack]\label{lem:slack}
For $\eta,x,y\ge0$ and $s=x+y\le1$,
\begin{equation}\label{eq:scalar}
 \mathcal I(\eta,x,y)\le \lambda \eta+(v-1)x+\phi y-L_0(s).
\end{equation}
Moreover, for $p,\tau\ge0$ with $p+\tau\le1$,
\begin{equation}\label{eq:gain}
     L_0(p)+\lambda\bigl(1-\theta(p,\tau)\bigr)\ge\lambda\tau .
\end{equation}
\end{lemma}
The proof, which reduces both inequalities to one-variable estimates, is given in Appendix~\ref{sec:scalarproof}.

\subsection{Summing over ordered pairs}\label{sec:sum}
\begin{proof}[Proof of \thmref{thm:load}]
Assume $Q>0$ and use the multipliers~\eqref{eq:mult}. The lower bound
below follows from~\eqref{eq:integral} and~\eqref{eq:loss}. For the
upper bound, sum~\eqref{eq:scalar} with weights $g_{cd}$ and
apply~\eqref{eq:budget}. Together these give
\begin{align*}
 -\beta T
 &\le\sum_{c,d}g_{cd}\mathcal I(\eta_{cd},x_{cd},y_{cd})\\
 &\le\lambda(T+U+h)+(v-1)Q+\phi T\\
 &\hspace{2em}-\sum_{c,d}g_{cd}
       \bigl(\lambda(1-\theta_{cd})+L_0(x_{cd}+y_{cd})\bigr).
\end{align*}
By~\eqref{eq:terminal}, $x_{cd}+y_{cd}=p_{dc}$. Since $g_{cd}=g_{dc}$,
reversing the indices in just the sum of the $L_0$ terms gives
\[
 \sum_{c,d}g_{cd}L_0(x_{cd}+y_{cd})
 =\sum_{c,d}g_{cd}L_0(p_{cd}).
\]
The multipliers $\theta_{cd}$ stay in their original orientation.
Applying~\eqref{eq:gain} to $(p_{cd},\tau_{cd})$ and summing shows
that the subtracted term is at least
$\lambda\sum_{c,d}g_{cd}\tau_{cd}=\lambda T$ by~\eqref{eq:terminal}.
After cancellation, we obtain
\[
            (1-v)Q\le(\phi+\beta)T+\lambda(U+h).
\]
Since $\Lambda=Q+2T+U$, it follows that
\[
 \Lambda\le\left(2+\frac{\phi+\beta}{1-v}\right)T
       +\left(1+\frac{\lambda}{1-v}\right)U
       +\frac{\lambda}{1-v}h
   =\alpha T+(1+\kappa)U+\kappa h,
\]
as claimed. The constants in~\eqref{eq:constants} evaluate to
$\alpha\approx3.325717926$, $\kappa\approx1.847851663$, and
$\alpha+1+\kappa\approx6.173569589$.
Appendix~\ref{sec:scalarproof} also verifies the stated strict decimal bounds.
\end{proof}

This proves \thmref{thm:main}. For partial inputs with increase-only
repair, the bound specializes to $\Lambda\le\alpha T+\kappa h$.
The next section uses this inequality to prove completion stability
and derive the tester of \thmref{thm:testing}.

\section{Completion stability and nonadaptive metric testing}\label{sec:complete}
Recall that a partial matrix is locally consistent if every fully specified
triangle satisfies all three triangle inequalities. A longer unbalanced
cycle can still prevent completion. We show that a single increase-only
nearness program repairs all such obstructions at a cost proportional to
the cost of the missing pairs.

Let $E_0$ be the specified pairs, let $\hole=E\setminus E_0$, and write
$h=c(\hole)$ for the cost of the missing pairs under the product costs
$c_{ij}=a_i a_j$. We use the packing selected in \pfref{sec:selection}
with $\decr=\varnothing$. In this case $U=0$, so \thmref{thm:load}
bounds the total load by $\alpha T+\kappa h$. It remains to bound $T$
in terms of $h$.

\subsection{Bounding path mass for all cycle lengths}\label{sec:mass}
For each supported path we identify a missing pair, namely the pair
joining its first vertex to its penultimate vertex.
We sample a whole path and compare this pair to the first step, using
the entropy argument of Tan and Teske~\cite[Section~5.3]{TT}.

\begin{lemma}[Path mass under local consistency]\label{lem:mass}
If the partial matrix is locally consistent, then the chosen
increase-only packing satisfies $T\le h$.
\end{lemma}
\begin{proof}
The claim is immediate if $T=0$. For $T>0$, switch from the window
distribution of \pfref{sec:entropy} to a distribution on whole paths.
Draw $P=(v_0,\ldots,v_k)$ with probability $z_P/T$. In this proof, set
\[
               (A,B,C,F)=(v_0,v_1,v_{k-1},v_k).
\]
Local consistency rules out $k=2$, so these four vertices are distinct.
The law of $(A,B,C,F)$ is invariant under reversal. Each path contributes
once to this distribution, regardless of its number of windows.

\paragraph{The pair $AC$ is missing.}
Suppose that $AC$ is specified. The triangle on $A,C,F$ is then fully
specified, since $CF$ is the last step of $P$ and $AF$ is its closing
edge. The prefix $R=(v_0,\ldots,v_{k-1})$ has at least two steps and
\[
          s(R)-s(P)=w(AC)+w(CF)-w(AF)\ge0 .
\]
In particular, $s(R)>0$. The new closing edge $AC$ consumes no capacity
in the increase-only packing. Moving mass from $P$ to $R$ therefore
removes the corresponding load on the last step and adds no load
elsewhere. A strict inequality would improve the dual objective.
Equality would preserve that objective and decrease $\Psi$ by one
per unit of mass. Both possibilities contradict the choice of $z$.
Hence $AC\in\hole$ and in particular $h>0$.

\paragraph{Exchanging final vertices.}
We show that $B$ and $F$ are conditionally independent given $A,C$.
The prefixes here may be arbitrarily long, so we give the exchange
argument for this distribution explicitly.

Fix $A=a,C=c$ with positive probability. Form a matrix $Z$ with rows
indexed by entire prefixes $R$ from $a$ to $c$ and columns indexed by
final vertices $f$. Set $Z_{Rf}$ equal to the mass of the path formed by
appending $f$ to $R$, with zero for an unrealized combination. Take two
positive entries in distinct rows and columns and exchange their final
vertices. Both resulting walks have at least three steps and distinct
endpoints. All required pairs are specified, since the column determines
both the last step $cf$ and the closing pair $af$.

The exchange preserves the combined step loads, counted with multiplicity,
and the combined penalty. It also preserves the sum of the signed excesses.
Indeed, the excess of a walk formed from $R$ and $f$ is
\[
                 -\sum_{e\in E(R)}w(e)+w(af)-w(cf).
\]
As in the proof of \lemref{lem:exchange}, remove a small equal mass from
the two original paths. Discard any exchanged walk of nonpositive excess
and erase closed subwalks in the remaining walks before assigning mass
to them. These operations cannot increase any load. A positive-excess
walk retains at least two steps after simplification, since a single
step has zero excess. Discarding a negative-excess walk or erasing a
subwalk of positive total weight would improve the primary objective.
If this objective is unchanged, discarding a zero-excess walk or erasing
a nonempty closed subwalk of weight zero would strictly decrease $\Psi$.
It follows that both exchanged walks are already simple paths of
positive excess.

Thus any positive row and positive column give a valid path.
Each path in the block determines just one row and one column.
Let $r_R$, $q_f$, and $Z_*$ denote the row sums, column sums, and total
mass of $Z$. Replacing $Z_{Rf}$ by $r_Rq_f/Z_*$ preserves all loads and
both linear objectives, since the contributions from the prefix and
the final vertex are additive. After normalization by $Z_*$, the product
distribution uniquely maximizes entropy at these marginals. As $Z_*$ is
fixed, the third packing criterion forces $Z_{Rf}=r_Rq_f/Z_*$.
The prefix determines $B$, proving the claimed conditional independence.

\paragraph{Comparing the first step with the missing pair.}
Conditioning reduces entropy. Reversal symmetry and the conditional
independence just proved give
\begin{align*}
 0&\le H(B\mid C,F)-H(B\mid A,C,F)\\
  &=H(C\mid A,B)-H(B\mid A,C)\\
  &=H(A,C)-H(A,B).
\end{align*}
For each ordered first step $(a,b)$, the event of starting with $(a,b)$
has the same probability as the event of ending with $(b,a)$.
The events are disjoint by simplicity, and both charge $ab$. Thus
$\Pr[(A,B)=(a,b)]\le c_{ab}/(2T)$. Taking logarithms on the support
and averaging gives the first inequality below. For the second, apply
\eqref{eq:gibbs} to $(A,C)$ with weights $c_{ac}/2$ over ordered
missing pairs, whose weights sum to $h$.
\[
 \log T\le H(A,B)+\E\log(c_{AB}/2),\qquad
 H(A,C)+\E\log(c_{AC}/2)\le\log h .
\]
Reversal gives $B$ and $C$ the same marginal law. Since
$\log(c_{ij}/2)=\log a_i+\log a_j-\log 2$, the two log-cost
expectations agree. Combining the inequalities gives $\log T\le\log h$.
\end{proof}

\subsection{Completion and triangle certificates}\label{sec:certificates}
\begin{proof}[Proof of \thmref{thm:completion}]
Solve~\eqref{eq:compact} once on the original partial matrix with
$\decr=\varnothing$. By \lemref{lem:support}, \thmref{thm:load},
and \lemref{lem:mass},
\[
        c(\Sone^+)\le\Lambda\le\alpha T+\kappa h
                \le(\alpha+\kappa)h\le5.174h.
\]
Each optimum fills every missing pair. Among the specified distances,
it can only increase entries in $\Sone^+$. The program can
be solved exactly in polynomial time on rational inputs.
\end{proof}

If all specified distances are positive, flooring the output distances
between distinct points at the smallest specified value preserves the
triangle inequalities and costs no additional edits. If no pair is
specified, assigning one to every pair gives a positive completion.
Even the preliminary estimate of \pfref{sec:firstbound} gives
$\Lambda\le5T+2h\le7h$. The refined estimate improves the constant
in both the completion bound and the following certificate.

\begin{corollary}[Triangle certificates]\label{cor:triangles}
For a complete input with product costs, let $L_\triangle$ be the
minimum of $\sum_{e\in E} c_e f_e$ over $f\ge0$ with
$\sum_{e\in C}f_e\ge1$ for every violated triangle $C$, counting all
three edges. Then unrestricted repair satisfies
\[
    L_\triangle\le L\le\Opt
       \le 3(1+\alpha+\kappa)L_\triangle\le18.522\,L_\triangle.
\]
With unit costs, every maximal family $\mathcal F$ of edge-disjoint
violated triangles satisfies
\[
           |\mathcal F|\le\Opt\le18.522\,|\mathcal F|.
\]
\end{corollary}
\begin{proof}
Every fractional regular cover covers the violated triangles, and
every repair gives an integral regular cover. Thus $L_\triangle\le L\le\Opt$.

Let $S$ be any set of pairs meeting every violated triangle. Deleting
$S$ leaves a locally consistent partial matrix with hole cost $c(S)$.
Apply \thmref{thm:completion}, charging also for every deleted pair.
The resulting unrestricted repair costs at most $(1+\alpha+\kappa)c(S)$.
For an optimal fractional triangle cover $f$, take
$S=\{e:f_e\ge1/3\}$. At least one edge of each violated triangle lies
in $S$, and $c(S)\le3L_\triangle$. This proves the first assertion.

For the second, each triangle of $\mathcal F$ requires a separate edit.
By maximality, the $3|\mathcal F|$ pairs in these triangles meet every
violated triangle. Taking these pairs as $S$ proves the upper bound.
\end{proof}

\subsection{Sampling unbalanced triangles}\label{sec:testing}
We return to complete inputs with unit edit costs, so $\Opt$ counts
unordered pairs. We apply the sampling argument of Tan and Teske~\cite[Lemma~6.6 and
Theorem~6.8]{TT}. The triangle certificate determines how large a
sample suffices. The tester need not construct a packing or solve a linear program.

\begin{proof}[Proof of \thmref{thm:testing}]
Fix any maximal family $\mathcal F$ of edge-disjoint unbalanced triangles
and write $N_\triangle=|\mathcal F|$. By \crefnum{cor:triangles},
$\Opt\le18.522N_\triangle\le19N_\triangle$. If the input is more than
$\varepsilon$ away from the pseudometrics, then $\Opt>\varepsilon n^2/2$,
so $N_\triangle>\varepsilon n^2/38$, by~\eqref{eq:tri-summary}.
Set $\delta=\varepsilon/76$. We analyze the triangle test under the
weaker assumption $N_\triangle\ge\delta n^2$ to allow for the extra
edits that zero pairs may require for a strict metric.

\paragraph{Probability of finding a triangle.}
Choose a uniformly random $r$-subset of $V$, where $6\le r<n$, and
query every pair in the subset. Reject if it contains an unbalanced
triangle. Let $X$ count the triangles in $\mathcal F$ whose three vertices
lie in the sample. A fixed set of $j$ vertices lies in the sample with
probability $p_j=\binom rj/\binom nj$ for $j\in\{3,5,6\}$, so
\[
                  \mu=\E X=N_\triangle p_3\ge\frac{\delta r^3}{8n}.
\]
Distinct triangles in $\mathcal F$ share at most one vertex. Each vertex
belongs to at most $D_0=\min\{N_\triangle,(n-1)/2\}$ triangles in
$\mathcal F$, since each uses two different incident edges.
At most $3N_\triangle D_0$ ordered pairs of distinct triangles share a
vertex, and each such pair lies in the sample with probability $p_5$.
Two vertex-disjoint triangles lie in the sample with probability
$p_6\le p_3^2$. Hence
\[
          \E X^2\le\mu+\mu^2+3N_\triangle D_0p_5.
\]
By Cauchy--Schwarz,
\begin{equation}\label{eq:sampling}
 \Pr[X>0]\ge\frac{\mu^2}{\E X^2}
 \ge\left(1+\frac{8n}{\delta r^3}
       +\frac{24}{r}\min\{\delta^{-1},n\}\right)^{-1}.
\end{equation}
For the last inequality, we used $p_5/p_3\le(r/n)^2$,
$p_3\ge(r/(2n))^3$, and $nD_0/N_\triangle\le\min\{1/(2\delta),n\}$.

\paragraph{Choosing the sample size.}
Let $B$ denote the expression in parentheses in~\eqref{eq:sampling}.
It depends only on $n$, $\varepsilon$, and $r$. Before making any queries,
choose $\lceil B\log3\rceil$ independent uniform $r$-subsets.
Reject if any subset contains an unbalanced triangle. The probability
of missing every triangle in $\mathcal F$ is at most
$(1-1/B)^{\lceil B\log3\rceil}\le1/3$. The total query count is
$O(Br^2)$, which gives
\begin{equation}\label{eq:query}
 O\left(r^2+\frac{n}{\varepsilon r}
              +r\min\{\varepsilon^{-1},n\}\right).
\end{equation}
If $\varepsilon\le n^{-2}$, inspect every pair. For larger $\varepsilon$,
substituting the sample sizes below into~\eqref{eq:query} gives the
indicated bounds.
\begin{center}
\begin{tabular}{@{}lll@{}}
\toprule
Range & Subset size $r$ before rounding & Queries\\
\midrule
$n^{-2}<\varepsilon\le n^{-1}$ & $\varepsilon^{-1/2}$
      & $O(n/\sqrt{\varepsilon})$\\
$n^{-1}<\varepsilon\le n^{-1/2}$ & $\sqrt n$
      & $O(\sqrt n/\varepsilon)$\\
$n^{-1/2}<\varepsilon\le1$ & $(n/\varepsilon)^{1/3}$
      & $O((n/\varepsilon)^{2/3})$\\
\bottomrule
\end{tabular}
\end{center}
Round $r$ up to the next integer if necessary and take at least six
vertices. If $r\ge n$ or $n<36$, inspect every pair instead.
Pseudometrics always pass the triangle test, so this proves the one-sided
upper bound in~\eqref{eq:rate} for pseudometrics.

\paragraph{Positive off-diagonal distances.}
The all-zero matrix satisfies every triangle inequality, yet every
off-diagonal entry must change to obtain a strict metric. For this target
we run both the triangle test and a test for zero pairs on every input.
We choose all queries for both tests before reading any answers and
reject if either test rejects.

Let $N_0$ count unordered pairs of weight zero, and let $\Opt_{\mathrm{strict}}$
be the minimum number of pair edits needed to obtain a strict metric.
Take an optimal pseudometric repair and raise each off-diagonal distance
below the smallest positive input distance to that minimum. Use one as the
minimum if the input is all zero. This preserves the triangle inequalities
and can break agreement only on zero pairs. Thus
\[
 \max\{\Opt,N_0\}\le\Opt_{\mathrm{strict}}\le\Opt+N_0\le19|\mathcal F|+N_0.
\]
If $2\Opt_{\mathrm{strict}}/n^2>\varepsilon$, then either
$\Opt>\varepsilon n^2/4$ or $N_0>\varepsilon n^2/4$.
In the first case, $|\mathcal F|>\varepsilon n^2/76=\delta n^2$,
so the triangle test rejects with probability at least $2/3$.

In the second case, a uniform unordered pair has weight zero with
probability at least $\varepsilon/2$. The zero-pair test samples
$\lceil2\log(3)/\varepsilon\rceil$ independent uniform pairs, or inspects
every pair if that costs fewer queries. It rejects upon finding a zero
pair, which occurs with probability at least $2/3$ in this case.
Its query cost is $O(\min\{n^2,\varepsilon^{-1}\})=
O(\mathcal Q(n,\varepsilon))$ in every regime.
Every strict metric passes both tests.

Tan and Teske~\cite[Theorem~6.12]{TT} proved the matching lower bound for
all sufficiently large $n$ and $0<\varepsilon\le1/80$.
Appendix~\ref{sec:testinglower} gives their argument in our normalization
for both metrics and pseudometrics.
\end{proof}

\section{Lower bounds and open questions}\label{sec:limits}
The first two subsections concern complete inputs with unit edit costs.
We distinguish the approximation ratio of metric nearness from the
integrality gap of fractional cycle covering. We then allow arbitrary
positive costs and show that the nearness ratio can be unbounded.

\subsection{A unique optimum with ratio tending to four}
Can choosing a sparsest $\ell_1$ optimum guarantee an approximation
factor below four? The family in \thmref{thm:lower} rules this out.
Its unique nearness optimum is a line metric.
We certify its uniqueness by a weighted sum of triangle inequalities
and determine the minimum edit count by partitioning the edges into
unbalanced cycles.

We use rational distances and scale them by $10m$ at the end.
Let $m\ge2$ be an integer, let $V=\{0,1,\ldots,2m\}$, and set $n=2m+1$ and
$\zeta=1/(10m)$. For a pair $i<j$, call $t=j-i$ its span. We call a
pair short if $t\le m$ and long otherwise. Define the edge weights by
\begin{equation}\label{eq:example}
 w(ij)=\begin{cases}
       t-\zeta t(t-1) & 1\le t\le m,\\
       t+\zeta & m<t<2m,\\
       2m & t=2m .
       \end{cases}
\end{equation}
The line metric $\widehat w^*(ij)=|j-i|$ agrees with $w$ on precisely the
$2m$ consecutive pairs and the outermost pair $\{0,2m\}$. To show that
it is the unique nearness optimum, we use a positive linear combination
of triangle inequalities. The coefficients are chosen so that every
short edge has the same positive coefficient and every long edge has
the corresponding negative coefficient.

\begin{lemma}[A signed sum of triangle inequalities]\label{lem:sign}
Set $\chi_{ij}=1$ for short pairs and $\chi_{ij}=-1$ for long pairs.
For $i<j<k$, let $b_{ijk}=3$ if the three cyclic gaps $j-i$, $k-j$, and
$n-k+i$ are all at most $m$, and let $b_{ijk}=1$ otherwise. For every
symmetric weight function $\widehat w$,
\begin{equation}\label{eq:identity}
 n\sum_{i<j}\chi_{ij}\widehat w(ij)
   =\sum_{i<j<k} b_{ijk}(\widehat w(ij)+\widehat w(jk)-\widehat w(ik)).
\end{equation}
\end{lemma}
\begin{proof}
We count the coefficient of an arbitrary edge of span $t$ on the
right-hand side. If all the $b_{ijk}$ were one, each of the $n-t-1$
vertices outside its interval would contribute $1$, and each of the
$t-1$ vertices inside would contribute $-1$. The coefficient would
therefore be $n-2t$. It remains to account for the triples with
$b_{ijk}=3$.

Suppose first that $t\le m$. A vertex inside the interval cannot give
three gaps of size at most $m$, since the complementary cyclic arc has
length $n-t>m$. A vertex outside splits that complementary arc into
two positive parts, both at most $m$ exactly when the first part is in
$[m+1-t,m]$. There are $t$ such vertices. Each contributes an additional
$2$, giving coefficient $n-2t+2t=n$.

If $t>m$, no exterior vertex qualifies because one of the gaps would
be $t$. The qualifying interior vertices split the interval into two
parts of size at most $m$, with the first in $[t-m,m]$. There are $n-t$
such vertices, each contributing an additional $-2$. The coefficient
is thus $n-2t-2(n-t)=-n$. This proves the identity.
\end{proof}

\begin{proof}[Proof of \thmref{thm:lower}]
For any $\widehat w\in\MET(V)$, we have
\begin{equation}\label{eq:cert}
 \sum_{i<j}|\widehat w(ij)-w(ij)|
 \ \ge\ \sum_{i<j}\chi_{ij}(\widehat w(ij)-w(ij))
 \ \ge\ -\sum_{i<j}\chi_{ij}w(ij),
\end{equation}
where the second inequality follows from \lemref{lem:sign} and the
triangle inequalities. The line metric $\widehat w^*$ attains equality
in both bounds because its changes have the required signs and all
triangle inequalities in~\eqref{eq:identity} are tight.

For any nearness optimum, equality in the second inequality and
positivity of every $b_{ijk}$ imply that
$\widehat w(ik)=\widehat w(ij)+\widehat w(jk)$ for all $i<j<k$.
Equality in the first inequality requires $\widehat w(i,i+1)\ge1$ for
all consecutive pairs and $\widehat w(0,2m)\le2m$. Additivity implies
\[
 \widehat w(0,2m)=\sum_{i=0}^{2m-1}\widehat w(i,i+1).
\]
All $2m$ terms must therefore be one. It follows that $\widehat w^*$
is the unique optimum.

We next show that the optimal edit count is the number of long pairs,
$N_{\rm long}=m(m+1)/2$. Each long pair can be written uniquely as
$\{i,m+j\}$ with $0\le i<j\le m$. For each such pair, consider the
cycle whose top edge is $\{i,m+j\}$ and whose remaining edges form the
path
\begin{equation}\label{eq:tile}
 P_{ij}=
 \begin{cases}
   (i,m,m+j)&j=i+1,\\
   (i,j-1,m+i+1,m+j)&j\ge i+2 .
 \end{cases}
\end{equation}
Every path is increasing and consists only of short edges. Its total
weight is at most the span of the top edge, whereas the weight of the
top edge exceeds that span, except for the pair $\{0,2m\}$. For this
last pair, the path has step spans $m-1,2,m-1$. The step of span two has
weight strictly below its span, so the cycle is unbalanced in this
case as well (see Figure~\ref{fig:lower}).

\begin{figure}[!htbp]
\centering
\begin{tikzpicture}[x=1.30cm,y=1cm,light/.style={line width=1.15pt,sea},
 heavy/.style={line width=1.05pt,brick,dashed},pt/.style={circle,inner sep=1.65pt,fill=ink}]
 \draw[slate!48] (0,0)--(8,0);
 \draw[light] (0,0) to[bend left=32] (3,0) to[bend left=32] (5,0) to[bend left=32] (8,0);
 \draw[heavy] (0,0) to[bend right=17] (8,0);
 \foreach \i in {0,...,8}{\node[pt] at (\i,0){}; \node[fill=white,inner sep=1pt] at (\i,-.24){$\i$};}
 \node[sea,above] at (1.5,.56) {$3-6\zeta$};
 \node[sea,above] at (4,.39) {$2-2\zeta$};
 \node[sea,above] at (6.5,.56) {$3-6\zeta$};
 \node[brick,fill=white,inner sep=1.5pt] at (4,-.99) {$8$};
\end{tikzpicture}
\caption{The outermost pair for $m=4$. The path $(0,3,5,8)$ has
observed length $8-14\zeta$. The closing observation is exactly the
line distance, yet this cycle is unbalanced.}
\label{fig:lower}
\end{figure}
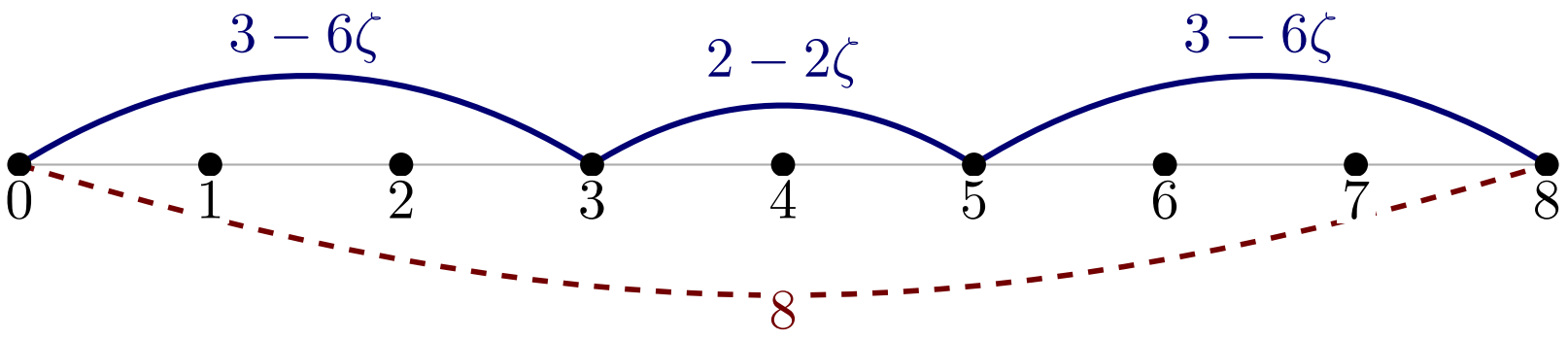

In fact, these cycles partition the edge set of the complete graph.
To see this, first consider the edges with both endpoints in
$\{0,\ldots,m\}$. Those incident to $m$ occur as the first steps in
the case $j=i+1$, and all others occur as the first steps in the case
$j\ge i+2$, each exactly once. Similarly, all edges with both endpoints
in $\{m,\ldots,2m\}$ occur exactly once as last steps. The short edges
not yet accounted for are precisely the pairs $\{x,m+y\}$ with
$1\le y\le x\le m-1$. They occur as the middle steps in the second
case, with $x=j-1$ and $y=i+1$. Finally, each long edge is the top edge
of its own cycle. Thus every fractional regular cover must spend at
least one unit on each of the $N_{\rm long}$ edge-disjoint unbalanced cycles,
and $L\ge N_{\rm long}$.

For the matching upper bound, define $f(t)=t-\zeta t(t-1)$ on
$[0,2m]$ and set $\widetilde w(ij)=f(|j-i|)$. The function $f$ is
increasing since $f'(t)=1-\zeta(2t-1)>0$ throughout this interval.
It vanishes at zero and satisfies
\[
 f(a)+f(b)-f(a+b)=2\zeta ab\ge0
 \qquad(a,b\ge0,\ a+b\le2m).
\]
In each triple, the longest span is the sum of the other
two spans. Monotonicity and the displayed inequality therefore imply
all three triangle inequalities. Hence $\widetilde w$ is a metric.
It changes exactly the long pairs, proving $L=\Opt=N_{\rm long}$.

On the other hand, the unique nearness optimum changes all but the
$2m+1$ pairs identified above. Its approximation ratio is therefore
\[
 \frac{\binom{2m+1}{2}-(2m+1)}{m(m+1)/2}
 =\frac{(2m+1)(m-1)}{m(m+1)/2}
 =4-\frac{6m+2}{m(m+1)}.
\]
Multiplying all weights by $10m$ gives positive integral observations
of size $O(m^2)$. This scales the nearness objective by the same factor
and leaves all edit counts unchanged, completing the proof.
\end{proof}

\subsection{Hardness and the fractional covering gap}
For the approximability of MVD itself, we recall the reduction from
Vertex Cover due to Fan, Raichel, and Van Buskirk~\cite{FRV}. The
three-value version used in~\cite{BLL} also gives an integrality gap
for fractional cycle covering.

\begin{proposition}\label{prop:VC}
An approximation for either unrestricted or increase-only MVD on
$\{1,2,3\}$-valued complete inputs yields a Vertex Cover approximation
with the same factor. For each version there are instances with
integrality gap at least $2-2/N$ on $N+1$ points, for every $N\ge2$.
\end{proposition}
\begin{proof}
Following~\cite{FRV,BLL}, add an apex $r$ to a graph $G=(W,E_G)$.
Set $w(ru)=1$ for $u\in W$, and set $w(uv)=3$ on $E_G$ and $2$ on other
pairs inside $W$. The unbalanced triangles are exactly
$(r,u,v)$ with $uv\in E_G$. A vertex cover gives an increase-only
repair by raising its corresponding apex edges to two. Indeed, the
two apex edges then sum to at least three on each original violation,
and any newly raised edge has weight two and hence cannot be the top
of a violated triangle. Conversely, from any repair select the vertices
with modified apex edges and one endpoint of each modified
edge of $E_G$. Every original unbalanced
triangle is hit, so this is a vertex cover of size at most the number
of edits. The optima coincide for both variants.

For the integrality gap, take $G=K_N$. Since every edge has weight
at least one and at most three, an unbalanced cycle must be a
triangle. In this instance all unbalanced triangles consist of two
edges incident to $r$ and one edge of weight three. Assigning a
fractional cover value of $1/2$ to every edge incident to $r$ covers
all such triangles, for either variant, at total cost $N/2$.
Conversely, assign packing mass $1/(N-1)$ to each unbalanced triangle,
split equally between its two orientations. The total load on each
edge incident to $r$ is one, and the load on any other edge is at most
one. This gives a feasible packing of mass
$\binom N2/(N-1)=N/2$. The fractional optimum is therefore $N/2$.
The integral optimum is the vertex cover number $N-1$ of $K_N$,
giving $\Opt/L=\Opt^+/L^+=2-2/N$.
\end{proof}

Proposition~\ref{prop:VC} transfers approximation hardness for Vertex
Cover to both variants of MVD. In particular, conditional on the
factor-two hardness result stated in the revised
preprint~\cite[Corollary~1.2]{VC}, approximating either variant within
$2-\varepsilon$ is NP-hard for every fixed $0<\varepsilon<1$.
This is distinct from the factor-four lower bound in
\thmref{thm:lower}, which concerns the nearness algorithm alone.

\subsection{Why arbitrary pair costs are different}
Here we consider unrestricted repair on complete inputs with arbitrary
positive pair costs. Nearness minimizes $\sum_e c_e|\widehat w(e)-w(e)|$,
while edit cost means $c(S(\widehat w))$. This problem is related to Multicut and
Length-Bounded Cut~\cite{FGRSV,CFLM}. Equation~\eqref{eq:product}
uses the factorization $c_{ij}=a_i a_j$. Over the class of all positive
pair costs, the approximation ratio of weighted nearness is unbounded,
even on complete inputs with a unique optimum.

\begin{proposition}\label{prop:cost}
For every $k\ge4$ there is a complete instance on $k+1$ points with
positive pair costs for which the unique weighted nearness optimum has
edit cost $k$, while some metric repair has edit cost less than $3/2$.
\end{proposition}
\begin{proof}
Let $V=\{0,\ldots,k\}$. Set the weight of each consecutive edge to
one and that of the outermost edge $\{0,k\}$ to $2k$, all at unit
cost. For every other pair $i<j$, set $w(ij)=2(j-i)$ and
$c_{ij}=k^{-2}$.

The cycle consisting of the consecutive edges and the outermost edge
is unbalanced, with excess $k$. Since all its edges have unit cost,
any metric repair has weighted absolute change at least $k$. The
line metric $d(ij)=2|j-i|$ attains this bound by increasing only
the consecutive edges. Let $\widehat w$ be any nearness optimum.
It must leave every edge outside the cycle unchanged. Moreover,
equality in the cycle bound forces
$\widehat w(0,k)=\sum_{i=0}^{k-1}\widehat w(i,i+1)$, since the
sum of absolute changes on the cycle is at least
$k+\sum_{i=0}^{k-1}\widehat w(i,i+1)-\widehat w(0,k)\ge k$.
Consequently, every subpath is tight. If the distance between the
endpoints of a subpath were smaller than its length, shortcutting it
would give a path from $0$ to $k$ shorter than $\widehat w(0,k)$.

Write $t_i=\widehat w(i,i+1)$ for $0\le i<k$. The edges of spans two
and three are all outside the cycle, since $k\ge4$. Their unchanged
weights and additivity imply
\[
 t_i+t_{i+1}=4,\qquad t_i+t_{i+1}+t_{i+2}=6
\]
whenever the indices are in range. For $0\le i\le k-3$, subtracting
the two-step sums starting at $i$ and at $i+1$, respectively, from
the three-step sum starting at $i$ gives $t_{i+2}=2$ and $t_i=2$.
The index ranges $[2,k-1]$ and $[0,k-3]$ together cover every index,
including when $k=4$. The nearness optimum is thus unique, and its
edit cost is $k$.

The unit-spaced line metric $\widetilde w(ij)=|j-i|$ preserves all
consecutive edges. It changes the outermost edge at unit cost and every
edge outside the cycle at cost $k^{-2}$, for a total edit cost of
\[
 1+\frac{\binom{k+1}{2}-(k+1)}{k^2}
 =1+\frac{(k+1)(k-2)}{2k^2}<\frac32.\qedhere
\]
\end{proof}

\subsection{Open questions}\label{sec:questions}
For unrestricted MVD on complete inputs with unit costs, consider the
supremum of $|S(\widehat w)|/\Opt$ over inputs with $\Opt>0$ and all
exact nearness optima $\widehat w$. It lies between $4$ and $6.174$.
Is the supremum $4$? In the lower-bound construction of \thmref{thm:lower}, we have
$L=\Opt$, so the gap cannot be explained solely by the fractional
covering relaxation. A related question is whether an algorithm other
than metric nearness can achieve an approximation ratio closer to the
factor two suggested by the Vertex Cover reduction.

For locally consistent partial inputs with product costs, one
increase-only nearness program suffices for \thmref{thm:completion}.
What is the smallest constant $b$ such that $c(\Sone^+)\le b h$ always
holds? On complete inputs with product costs,
\crefnum{cor:triangles} gives $L_\triangle\le L\le\Opt\le18.522L_\triangle$.
Can a direct comparison of fractional triangle covers and fractional
cycle covers improve the bound on $L/L_\triangle$ when $L_\triangle>0$?

Finally, \thmref{thm:testing} settles the nonadaptive query complexity
in the range of $\varepsilon$ for which matching lower bounds are
known. How much can adaptivity help? For fixed
$0<\varepsilon\le1/80$, the nonadaptive complexity is
$\Theta(n^{2/3})$, whereas the adaptive lower bound of Tan and
Teske~\cite[Theorem~6.12]{TT} is $\Omega(\sqrt{n/\log n})$.
Closing this gap remains open.

\medskip
\noindent\textbf{AI disclosure.}
OpenAI's ChatGPT assisted in developing, checking, and refining some of the mathematical arguments in this paper. It also assisted in polishing the exposition and improving the LaTeX source of the manuscript.

\appendix

\section{The nonadaptive testing lower bound of Tan and Teske}\label{sec:testinglower}
We give the proof of the lower bound in \thmref{thm:testing} due to Tan
and Teske~\cite[Theorem~6.12]{TT}. We use their construction of tight
triangles, perturbations, and random relabeling~\cite[Lemmas~4.10,
6.3--6.5, 6.7 and Theorem~6.8]{TT}, with a single choice of parameters
covering all four ranges in~\eqref{eq:rate}. One distribution consists of
positive metrics. The other consists of matrices more than $\varepsilon$
away even from the pseudometrics. The distributions give nearly identical
answers to any fixed set of queries unless the queries include all three
edges of a designated triangle.

\subsection{A metric with many tight triangles}
Call a triangle \emph{tight} if one of its triangle inequalities holds
with equality. Fix sufficiently large $n$ and $0<\varepsilon\le1/80$, and set
\[
 N=\lceil\varepsilon n^2\rceil,\qquad
 m=\min\{N,\lfloor n/4\rfloor\},\qquad
 a=\lceil N/m\rceil.
\]
We have $N\le am<N+m\le2N$ and $2m+2a-1\le n$.
For the second bound, $m\le n/4$. If $m=N$, then $a=1$.
Otherwise $m\ge n/5$ and $a\le 1+5N/n\le n/4$ for sufficiently large $n$.
Choose three disjoint vertex sets
$\{x_1,\ldots,x_m\}$, $\{y_1,\ldots,y_a\}$, and
$\{z_2,\ldots,z_{m+a}\}$. Add vertices to obtain a set $V$ of size $n$.
On the complete graph $G=(V,E)$, set $\eta=1/(100n^2)$ and define
\begin{align*}
 w(x_i,y_j)&=10+\eta(i+j)^2,\\
 w(y_j,z_k)&=10-2\eta jk,\\
 w(x_i,z_k)&=20+\eta(2ik-k^2).
\end{align*}
Give all remaining edges weight $15$. For a triangle $(x_i,y_j,z_k)$,
the slack in the triangle inequality at $y_j$ is
\[
 w(x_i,y_j)+w(y_j,z_k)-w(x_i,z_k)=\eta(i+j-k)^2.
\]
Every triangle inequality outside this family has slack greater than four.
Indeed, at $\eta=0$ each such slack is at least five, and introducing
$\eta$ changes each weight by at most $3/100$.
Thus $w$ is a positive metric whose only tight triangles are the $am$
members of $\mathcal T=\{(x_i,y_j,z_{i+j}):1\le i\le m,\ 1\le j\le a\}$.
Each pair belongs to at most one triangle in $\mathcal T$, since any two
of $i,j,k$ determine the third under $k=i+j$. In particular, for each
center $y_j$, the $m$ opposite pairs $\{x_i,z_{i+j}\}$ form a matching.

\subsection{Hiding the sign of the slack}
Fix a sign $s\in\{-1,1\}$ for the entire input and put $B=n^6$.
For each triangle in $\mathcal T$, draw two integers $X,Y$ uniformly
from $[-B,B]$, with all $2am$ draws mutually independent.

For each such triangle, perturb its three edge weights by
\[
 \bigl(\Delta w(x_i,y_j),\,\Delta w(y_j,z_{i+j}),\,\Delta w(x_i,z_{i+j})\bigr)
     =\frac{\eta}{100B}(X,Y,X+Y+s).
\]
Edge-disjointness ensures that each edge is perturbed at
most once. Relabel $V$ by a uniform random permutation and denote the
resulting input distribution by $\mathsf P_s$.

Each formerly tight inequality now has slack $-s\eta/(100B)$.
Every other inequality had slack at least $\eta$ and loses less than
$\eta/10$, since each weight changes by at most $3\eta/100$. All weights
remain positive. Thus $\mathsf P_{-1}$ is supported on positive metrics,
whereas every input from $\mathsf P_1$ has $am$ edge-disjoint unbalanced
triangles. Any repair to a pseudometric must change at least $am$ pairs,
or a fraction $2am/n^2\ge2\varepsilon>\varepsilon$ of the matrix entries.

Consider a nonadaptive tester making at most $q$ queries on every run.
Fix its random coins. Let $G_q$ be the simple graph on $V$ whose edges
are the distinct queried pairs, so $|E(G_q)|\le q$. Let $E_*$ be the event that
the random relabeling maps all three edges of some triangle in
$\mathcal T$ into $G_q$. We claim that the acceptance probabilities on
$\mathsf P_{-1}$ and $\mathsf P_1$ differ by at most
$\Pr(E_*)+2am/(2B+1)$.

Use the same relabeling for both inputs and fix its value outside $E_*$.
The tester sees at most two coordinates of each perturbation.
If the third coordinate is hidden, the observed coordinates have the same
law for both signs. If the third coordinate is visible, couple the two
experiments to share whichever of $X$ and $Y$ the tester sees.
If it sees neither, couple them to share $X$. Conditional on this common
value, the third coordinate is uniform on a grid of $2B+1$ points.
Changing the sign shifts the grid by two steps, so we can couple the
third coordinates to agree with probability $1-2/(2B+1)$.
Couple the triangles independently. A union bound gives a probability of
disagreement of at most $2am/(2B+1)$. Averaging over the relabeling and
allowing disagreement on $E_*$ proves the claim.

\subsection{Bounding the probability of observing a triangle}
\paragraph{Counting triangles.}
Let $A$ be the adjacency matrix of $G_q$ and let $\lambda_i$ be its
eigenvalues. Each triangle contributes six closed walks of length three,
so $G_q$ contains $\operatorname{tr}(A^3)/6$ triangles. Since
$\sum_i\lambda_i^2=\operatorname{tr}(A^2)\le2q$, we have
\[
 \operatorname{tr}(A^3)=\sum_i\lambda_i^3
 \le\max_i|\lambda_i|\sum_i\lambda_i^2
 \le\Big(\sum_i\lambda_i^2\Big)^{3/2}
 \le(2q)^{3/2}.
\]
The relabeling maps each triangle in $\mathcal T$ to a uniform unordered
triple. A union bound over the $am$ triangles gives
$\Pr(E_*)=O(amq^{3/2}/n^3)$.

\paragraph{Counting around a center.}
Fix $y_j$ and condition on its image being a vertex $v$ of $G_q$ with
degree $d_v$. Each of the $m$ opposite pairs maps to a uniform unordered
pair outside $v$. To observe all three edges of the corresponding triangle,
the tester must query the pairs joining $v$ to both images. A union bound
over the $m$ opposite pairs, followed by averaging over $v$ and summing
over the $a$ centers, gives
\[
 \Pr(E_*)\le\frac{a}{n}\sum_v
 \min\left\{1,\frac{m\binom{d_v}{2}}{\binom{n-1}{2}}\right\}
 =O\left(\frac{a\sqrt m\,q}{n^2}\right),
\]
where the last bound uses $\min\{1,t\}\le\sqrt t$ for $t\ge0$ and
$\sum_v d_v\le2q$.

\paragraph{The query lower bound.}
Both estimates hold for every choice of the tester's coins.
A two-sided tester accepts with probability at least $2/3$ on
$\mathsf P_{-1}$ and at most $1/3$ on $\mathsf P_1$.
Averaging the coupling bound over the coins therefore gives
$\Pr(E_*)\ge1/3-2am/(2B+1)=1/3-o(1)$, now over both the coins and the
relabeling. Combining the two estimates with $N\le am<2N$ yields
\[
 q=\Omega\left(\max\left\{\frac{n^2}{N^{2/3}},
                           \frac{n^2\sqrt m}{N}\right\}\right).
\]
For $N\le n/4$, we have $m=N$, and the second term dominates with value
$n^2/\sqrt N$. For $N>n/4$, we have $m=\Theta(n)$, so the second term
has order $n^{5/2}/N$. It matches the first term at $N=\Theta(n^{3/2})$.
Since $n^2/\sqrt N$ and $n^{5/2}/N$ have the same order for
$n/4\le N\le n$, we can use $n$ as the first transition point.
Substituting $N=\lceil\varepsilon n^2\rceil$, including $N=1$ for
$\varepsilon\le n^{-2}$, gives $\Omega(\mathcal Q(n,\varepsilon))$ in
all four ranges of~\eqref{eq:rate}. The argument applies to both metrics
and pseudometrics.

\section{Proof of the rank integral estimates}\label{sec:scalarproof}
We prove \lemref{lem:slack} and verify the numerical bounds in
\thmref{thm:load}. We use the constants in~\eqref{eq:constants}, the
integral $\mathcal I$ from \lemref{lem:integral}, the function $L_0$
from \pfref{sec:scalar}, and the multiplier $\theta$ in~\eqref{eq:mult}.

\begin{proof}[Proof of \lemref{lem:slack}]
Recall that $\eta,x,y\ge0$ and $s=x+y\le1$. We first
prove~\eqref{eq:scalar} by rescaling the integral. For
$0<u\le1$ let $\lambda_u=-\log(1-e^{-u})$, so that $\lambda_v=\lambda$.
We claim that for $B\ge0$ and $0\le Y\le1$,
\begin{equation}\label{eq:unit-integral}
 \int_{B+Y}^{B+1}\log t\,\dif t-\lambda_u B+Y\log u\le u-1 .
\end{equation}
For fixed $B$ and $B+Y>0$, the derivative with respect to $Y$ is
$\log(u/(B+Y))$. By continuity of the integral at $B=Y=0$, the
maximizer in all cases is $Y=\max\{0,u-B\}\in[0,1]$.

First suppose $B\ge u$, so the maximizing $Y$ is zero. The derivative
of $\int_B^{B+1}\log t\,\dif t-\lambda_u B$ with respect to $B>0$ is
$\log((B+1)/B)-\lambda_u$. It decreases from $+\infty$ to
$-\lambda_u$. The unrestricted maximum over $B\ge0$ is attained at
$B=e^u-1\ge u$, where $\log(B+1)=u$ and $\log((B+1)/B)=\lambda_u$.
Substitution gives the value $u-1$.
For $0\le B\le u$, substitute the maximizing value $Y=u-B$ into the
left side of~\eqref{eq:unit-integral} to obtain
\[
       (B+1)\log(B+1)-B-1+u-B(\lambda_u+\log u).
\]
This expression is convex in $B$. At $B=0$ its value is $u-1$,
and at $B=u$ the preceding case gives the same upper bound. This proves
\eqref{eq:unit-integral}.

If $s=0$, then $x=y=0$, so~\eqref{eq:scalar} holds immediately.
Otherwise, set $B=\eta/s$, $Y=y/s$, and $u=\min\{v/s,1\}$.
Since $s\le1$, we have $u\ge v$, and hence $\lambda_u\le\lambda$.
Changing variables in the integral and applying~\eqref{eq:unit-integral}
now gives
\[
 \mathcal I(\eta,x,y)\le \lambda \eta+s(u-1)-y\log u+x\log s .
\]
For $s\ge v$, substituting $u=v/s$ makes the terms following
$\lambda\eta$ equal to $v-s-y\log v+s\log s$, which is precisely
$(v-1)x+\phi y-L_0(s)$. For $s\le v$, we have $u=1$ and
$x\log s\le x\log v$. As $L_0(s)=\phi s$, the latter equals
$(v-1)x+\phi y-L_0(s)$. This proves the first inequality.

It remains to prove~\eqref{eq:gain}. If $p=0$, it follows directly
from~\eqref{eq:mult} and $0\le\tau\le1$. Fix $p>0$. As the maximum
of a constant and an exponential, $\theta(p,\tau)$ is convex in
$\tau$. The difference between the left and right sides of
\eqref{eq:gain} is thus concave in $\tau\in[0,1-p]$. It suffices to
check the endpoints. At $\tau=0$ use $L_0(p)\ge0$. At $\tau=1-p$,
if $\theta(p,\tau)=p$, the inequality also follows from $L_0(p)\ge0$.
Otherwise let $z=(1-p)/p$. Dividing the required inequality by $p$
and using the two branches of $L_0$ gives the equivalent inequality
\begin{equation}\label{eq:one-var}
 \lambda\big((1+z)e^{-\beta z}-1\big)
 \le
 \begin{cases}
 \log(1+z)-vz & 0\le z\le v^{-1}-1,\\
 \phi & z\ge v^{-1}-1 .
 \end{cases}
\end{equation}
Let $D(z)$ be the right side minus the left in~\eqref{eq:one-var}.
We have $D(0)=0$. On the first interval, $1-v(1+z)\ge0$. Hence
$e^{\beta z}\ge1+\beta z$ gives
\begin{align*}
 &(1+z)e^{\beta z}D'(z)\\
 &\quad\ge (1-v(1+z))(1+\beta z)-\lambda(1+z)(1-\beta(1+z))\\
 &\quad =1-v-\lambda(1-\beta)
       +\bigl(\beta(1-v)-v-\lambda(1-2\beta)\bigr)z
       +\beta(\lambda-v)z^2\\
 &\quad >0.023-0.165z+0.332z^2>0 .
\end{align*}
The numerical coefficient bounds follow from
$0.40546<v<0.40547$ and $1.09861<\lambda<1.09862$, together with
$\beta=12/25$. The last quadratic has leading coefficient $0.332$ and
discriminant $-0.003319$, so it is strictly positive. Thus $D$ is
increasing on this interval, proving~\eqref{eq:one-var} there. On the second interval the
left side is decreasing, since $\beta>v$ and $1+z\ge1/v$.
The right side is constant and agrees with the first branch at the
breakpoint. Hence the inequality holds there as well, completing the
proof of~\eqref{eq:gain}.
\end{proof}

\paragraph{Numerical constants.}
For $t>0$, set $r=(t-1)/(t+1)$. The expansion
\[
 \log t=2\sum_{j\ge0}\frac{r^{2j+1}}{2j+1}
\]
has absolute tail after $j=20$ bounded by
$2|r|^{43}/(43(1-r^2))$. Applying it to $t=3/2$ and $t=3$, and using
monotonicity to bound $\log v$ from rational bounds on $v$, verifies
$0.40546<v<0.40547$ and $1.09861<\lambda<1.09862$ as well as
$\alpha<3.326$, $\kappa<1.848$, and $\alpha+1+\kappa<6.174$ in
\eqref{eq:constants}. It follows that $\alpha+\kappa<5.174$ and
$3(1+\alpha+\kappa)<18.522$, as used in
\thmref{thm:completion} and \crefnum{cor:triangles}.

\end{document}